\documentclass[%
reprint,
nofootinbib,
 amsmath,amssymb,
 aps,
 prd,
floatfix, 
twocolumn]{revtex4-2}
\usepackage{url}
\usepackage{natbib}
\usepackage{hyperref}
\usepackage{graphicx}
\usepackage{dcolumn}
\usepackage{adjustbox}
\usepackage{bm}
\usepackage{aas_macros}
\usepackage{multirow}
\usepackage{tabularray}
\usepackage{booktabs}
\usepackage{xcolor}

\begin{document}
\defcitealias{Hadzhiyska2025}{H25}
\defcitealias{Hadzhiyska2026}{H26}
\defcitealias{Qu2026}{Q26}
\preprint{APS/123-QED}

\title{Tracing baryons with kinematic Sunyaev-Zel'dovich effect and Fast Radio Bursts}
\author{Alina Sabyr$^{1,2}$}
\email{asabyr@berkeley.edu}
\author{Simone Ferraro$^{2,1}$}
\author{Boryana Hadzhiyska$^{3,4}$}
\affiliation{$^{1}$Berkeley Center for Cosmological Physics, Department of Physics, University of California, Berkeley, CA 94720, USA}
\affiliation{$^{2}$Lawrence Berkeley National Laboratory, One Cyclotron Road, Berkeley, CA 94720, USA}
\affiliation{$^{3}$Institute of Astronomy, Madingley Road, Cambridge, CB3 0HA, UK}
\affiliation{$^{4}$Kavli Institute for Cosmology Cambridge, Madingley Road, Cambridge, CB3 0HA, UK}
\date{\today}
\begin{abstract}
Kinematic Sunyaev-Zel'dovich effect (kSZ) and dispersion measure (DM) of Fast Radio Bursts (FRBs) are direct probes of the electron density in the Universe. In this work, we study their complementarity in mapping the distribution of baryons via cross-correlations in real and Fourier spaces with Large Scale Structure surveys such as the Dark Energy Spectroscopic Instrument (DESI). In particular, we consider future kSZ constraints from Simons Observatory and different scenarios for localized FRB samples: N$^{\rm tot}_{\rm FRB}=10^{2}/10^{3}/10^{4}/10^{5}$ and noise levels $\sigma_{\rm FRB}=100/200/300$ pc/cm$^{3}$, corresponding to current catalogs and upcoming observations from dedicated surveys. We compute forecasts on optical depth, $\tau$, stacked on positions of galaxies in real space and, equivalently, on the angular cross-power spectrum $C_{\ell}^{\tau g}$ in Fourier space. We find that for most configurations studied, kSZ performs better on small scales, while FRBs provide tighter constraints on large scales and in cross-correlations with low-$z$ galaxy samples. Together they allow the mapping of baryons across a wide range of scales and galaxy populations. 
\end{abstract}
\maketitle
\section{Introduction}

Ordinary or `baryonic' matter makes up $\approx5\%$ of the Universe's energy density as constrained by the cosmic microwave background (CMB) \cite{Hinshaw2013, Planck2018} and the Big Bang nucleosynthesis (BBN) \cite{Steigman2007, Cooke2018}. At low redshifts ($z\lessapprox2$), only a small fraction of all baryons is observed in galaxies and galaxy clusters or via Lyman-$\alpha$ absorption, while most baryons are thought to reside in the ionized warm-hot intergalactic medium (WHIM). The latter is difficult to detect because it is too cold and low-density to be observed via X-ray emission, but too warm for Lyman-$\alpha$ absorption. The resulting deficit in the baryons observed at low redshift compared to the constraints from the CMB and BBN is commonly referred to as the `missing baryons' problem (e.g., \cite{Fukugita1998, CenOstriker1999, Bregman2007, Shull2012, McQuinn2016}). 

In recent years, baryon probes such as the kinematic Sunyaev-Zel'dovich (kSZ) effect, which linearly traces the electrons, have been successfully used to localize the missing baryons, reconciling the baryon density constraints between low and high redshift (e.g., \cite{Hill2016proj_fields, Hadzhiyska:2025mvt}). kSZ effect is the shift in the CMB temperature due to the Compton scattering of the CMB photons off of free electrons with non-zero line-of-sight (LOS) velocities \cite{Sunyaev1972, Sunyaev1980}. Thus, it is sensitive to the electron momenta and is an excellent probe of the electron density or the large-scale peculiar velocity field (e.g., \cite{Hill2016proj_fields, Ferraro:2016ymw, Kusiak2021, Hadzhiyska2025, Hotinli2025, McCarthy2025, Hadzhiyska2026, Qu2026}). 

Because of its sensitivity to the electron distribution, kSZ can be used to probe astrophysical feedback processes that push baryons out from the centers of halos. Understanding baryonic feedback is critical for a complete picture of how galaxies evolve and for utilizing the next-generation cosmological surveys to their full potential. For example, with the current resolution and noise levels, cosmic shear data is increasingly sensitive to the distribution of baryons on small scales, which can lead to biases in cosmological constraints from weak gravitational lensing (e.g.,\cite{Chisari2019, Schneider2019, Bigwood2024}). 

While to date, kSZ has been measured using a variety of techniques, in this work we will focus on cross-correlations of kSZ with galaxies. In particular, in real space we will consider the velocity-weighted kSZ stacking using compensated aperture photometry (CAP) (see e.g., \cite{cap2016, cap2021, RiedGuachalla2025, Hadzhiyska2025, Hadzhiyska2026, Qu2026}). The real-space measurement has two main characteristics. First, it often uses a CAP filter of varying apertures centered around galaxies to extract the mean electron density profile of a galaxy sample. Secondly, using galaxy overdensity data, radial velocities are estimated via the continuity equation, and a velocity-weighted stacking on galaxies is performed. This step is necessary to avoid the cancellation of the kSZ effect because velocities are equally likely to be in opposite directions, away or towards the observer. In Fourier space, we will consider the electron-galaxy angular cross-power spectrum, which is proportional to the cross-power spectrum between a momentum map constructed from the radial velocities and a CMB map (see e.g., \cite{Harscouet2025, Hadzhiyska2026, Qu2026}).  

One of the limitations of extracting the electron density information with kSZ is that on large scales, the dominant source of noise is the primary CMB. Thus, even with improved noise from current and future CMB data such as the Simons Observatory\footnote{\url{https://simonsobservatory.org/}} (SO) \cite{SOnoise, SOnoise_enhanced}, the constraints at large aperture radii or low multipole moments $\ell$ can only improve by increasing the number of galaxies in the stacking or by improving the velocity estimates. This limitation motivates the work presented in this paper, where we study how complementary Fast Radio Bursts (FRBs) can be to the kSZ measurements in the near future.

FRBs are short-lived transients, which trace the electron density in the Universe through the dispersion of their radio pulses. The time delay between the arrival of photons at the highest and lowest frequencies is directly proportional to the integrated LOS electron density, a quantity called dispersion measure (DM). Of particular interest to cosmological studies are localized FRBs, which have been associated with a host galaxy and, thus, have a precise redshift. Similar to kSZ, such localized FRBs have recently been used to locate the `missing baryons' at low redshift (e.g., \cite{Macquert2020, Connor2025}). While the current sample of localized FRBs is $O(100)$, thousands of FRBs are expected to be localized with sub-arcsecond precision in the near future with surveys such as the Deep Synoptic Array\footnote{\url{https://www.deepsynoptic.org/overview}} (DSA) \cite{DSA2019, DSA2026},  Canadian Hydrogen Intensity Mapping Experiment\footnote{\url{https://chime-experiment.ca/}}(CHIME) outriggers \cite{chime_outrigger}, the Canadian Hydrogen Observatory and Radio-transient Detector \footnote{\url{https://www.chord-observatory.ca/home}}(CHORD)\cite{chord}, and the Square Kilometre Array \footnote{\url{https://www.skao.int/en}}(SKA) \cite{ska, ska_frb_numbers2020}. 

Various works have studied the potential of FRBs to probe cosmology and astrophysics, alone or when combined with other tracers: for example, via cross correlations with galaxies (e.g., \cite{Sharma2025, Hussaini2025, Ebina2026, Wang2025, McCarty2026}), weak gravitational lensing (e.g., \cite{Wayland2026, Leung2025}), CMB lensing \cite{Sullivan2026}, and thermal Sunyaev-Zel'dovich effect (e.g., \cite{Medlock2026, Takahashi2025}), as unbiased tracers of the large-scale matter field (e.g., \cite{Shion2026, Ebina2026}), or via one-point statistics and variance (e.g., \cite{Macquert2020, Connor2025, Sharma2026supp_matter, Sabyr2026}). See also Ref. \cite{Sharma2026anthology} for recent work on measuring FRB DM cross-correlations with several baryon and large-scale structure tracers using unlocalized FRBs. With respect to the kSZ effect, Ref.~\cite{Madhavacheril2019} demonstrated that FRBs can break the optical depth degeneracy in kSZ measurements via independent constraints on the 3-D electron-galaxy power spectrum, offering another way that kSZ can be effectively used as a probe of the large-scale velocity field, and highlighted their complementarity due to sensitivities to different scales. Recently, Ref.~\cite{McCarty2026} performed a DM-galaxy cross-correlation measurement in real and Fourier space using a similar approach to the kSZ measurements presented in \cite{Hadzhiyska2026}, showing the first data-derived comparison between the two probes and attempting to break the optical depth degeneracy in kSZ. 

In this work, we present forecast comparisons between kSZ and FRBs, similar to those in Ref.~\cite{Madhavacheril2019} but focusing on constraints on the electron distribution from real-space measurements and angular cross-power spectra (see also Ref.~\cite{Ebina2026ksz} for the scale sensitivity breakdown between FRBs and kSZ). In real space, we compute forecasts on the mean halo optical depth profiles from a velocity-stacked kSZ measurement and the FRB DM. In the latter case, instead of a CMB temperature map, we assume a map of FRB DM with non-zero values at the locations of observed FRBs with redshifts higher than the galaxies that we are considering in the stacking. In Fourier space, we compute forecasts on the galaxy-optical depth cross-power spectrum. Our main results are summarized in Fig.~\ref{fig:compare_FRB_SO_Fourier} and Fig. ~\ref{fig:compare_FRB_SO}. 

The remainder of this paper is organized as follows. In Sec.~\ref{sec:signals}, we define kSZ and FRB DM and how we estimate noise in their measurements. In Sec.~\ref{sec:theory_fourier}, we present the formalism for the Fourier-space signals and forecasts. In Sec.~\ref{sec:theory_real}, we define the CAP-filtered kSZ and FRB DM and the associated real-space forecast formalism. In Sec. ~\ref{sec:results_fourier} and Sec. ~\ref{sec:results_real}, we present the Fourier- and real-space results, respectively. We discuss our results and conclusions in Sec. \ref{sec:conclusion}. 

Throughout this work we assume flat $\Lambda$CDM cosmology based on the results from \emph{Planck} (best-fit TT,TE,EE+lowE+lensing) \cite{Planck2018}: physical cold dark matter and baryon densities today $\Omega_{c}h^{2}=0.1201$ and $\Omega_{b}h^{2}=0.0224$, Hubble constant $H_{0}=67.32$  with $h\equiv H_{0}/(100$ km/s/Mpc), scalar spectral index $n_{s}=0.9661$ and amplitude $\ln(10^{10}A_{s})=3.045$, and optical depth to reionization $\tau_{\rm reio}=0.0543$. We assume no massive neutrinos, $\sum m_{\nu}=0$ eV.

\section{Signals and noise}\label{sec:signals}
Both the kinematic Sunyaev-Zel'dovich (kSZ) effect and dispersion measure (DM) of Fast Radio Bursts (FRBs) are proportional to the integrated electron density along the line of sight (LOS). For simplicity and clarity, we will compute the forecasts in this paper on optical depth to Thomson scattering $\tau$, which can be generally defined as:
\begin{equation}\label{eq:tau}
    \tau(\bm{\hat{n}})=\sigma_{T}\int_{\rm LOS}dln_{e}(\bm{\hat{n}},l)
\end{equation}

\noindent where $\sigma_{T}$ is the Thomson cross-section, $n_{e}$ is the physical 3D electron density, $\bm{\hat{n}}$ corresponds to a spatial position in the sky, and $l$ is the proper distance. Below we define kSZ and FRB DM, and the corresponding noise in their measurements that we use in our forecasts throughout the paper. Unless noted otherwise, all kSZ and FRB DM quantities are plotted and quoted after converting to $\tau$. For conciseness, we denote all quantities with either `kSZ' or `$\mathcal{D}$' for FRB DM without explicitly stating that we are referring to $\tau$ from a kSZ or FRB DM measurement.

In this work, we consider cross-correlations with two galaxy tracers: Dark Energy Spectroscopic Instrument (DESI)-like Bright Galaxy Survey (BGS) galaxies and Luminous Red Galaxies (LRG). LRGs span redshifts $0.4\lesssim z \lesssim 1.2$ and have a close to constant comoving density of $5\times10^{-4}h^{3}$Mpc$^{-3}$ between $0.4\lesssim z \lesssim 0.8$ \cite{Zhou2023}. BGS galaxies are observed at lower redshifts $z \lesssim 0.6$, probe lower-mass halos, and have higher number densities \cite{Hahn2023}. Considering both BGS and LRG samples in this work allows us to compare how kSZ and FRBs compare in different regimes of galaxy redshifts and number densities. For forecasts, we use approximate redshift distributions and densities based on the ones presented in Ref. \cite{Hahn2023} and Ref. \cite{Zhou2023}. We provide the details for those in Sec.~\ref{sec:theory_fourier}. For comparisons with Ref.~\cite{Hadzhiyska2026} (hereafter \citetalias{Hadzhiyska2026}) and Ref.~\cite{Qu2026} (hereafter \citetalias{Qu2026}), we use the galaxy redshift distributions directly from those analyses.

\subsection{kSZ}
To lowest order, the CMB temperature fluctuation induced by the kSZ effect is given by:
\begin{equation}\label{eq:ksz_def}
\begin{split}
    \frac{\Delta T_{\rm kSZ}(\bm{\hat{n}})}{T_{\rm CMB}}=-\sigma_{T}\int^{l(z_{\rm rec})} dl n_{e}(\bm{\hat{n}},l)\frac{\bm{v}_{e}(\bm{\hat{n}},l)}{c}\cdot\bm{\hat{n}}\\
    =-\sigma_{T}\int^{\chi_{\rm rec}} d\chi\frac{n_{e,0}(\bm{\hat{n}})}{a^{2}(\chi)}\frac{\bm{v}_{e}(\bm{\hat{n}},\chi)}{c}\cdot\bm{\hat{n}}
\end{split}
\end{equation}
where $T_{\rm CMB}=2.7255$ K is the CMB temperature today, $\bm{v}_{e}$ is the electron peculiar velocity, $c$ is the speed of light, $z_{\rm rec}\approx1100$ is the redshift of recombination, $\chi$ is the comoving distance, $n_{e,0}$ is the electron density today, $a\equiv1/(1+z)$ is the scale factor. To rewrite the expression in terms of the comoving distance, we used $dl=d\chi a(\chi)$ and $n_e(z)=n_{e,0}(1+z)^{3}$. Note that since $\tau\ll1$ for $z<1$, we will ignore the $e^{-\tau}$ term that formally is included in the kSZ definition to account for the re-scattering of the CMB photons on free electrons (e.g., \cite{cap2021,planck2016reio}).

\begin{figure}
    \centering
    \includegraphics[width=\linewidth]{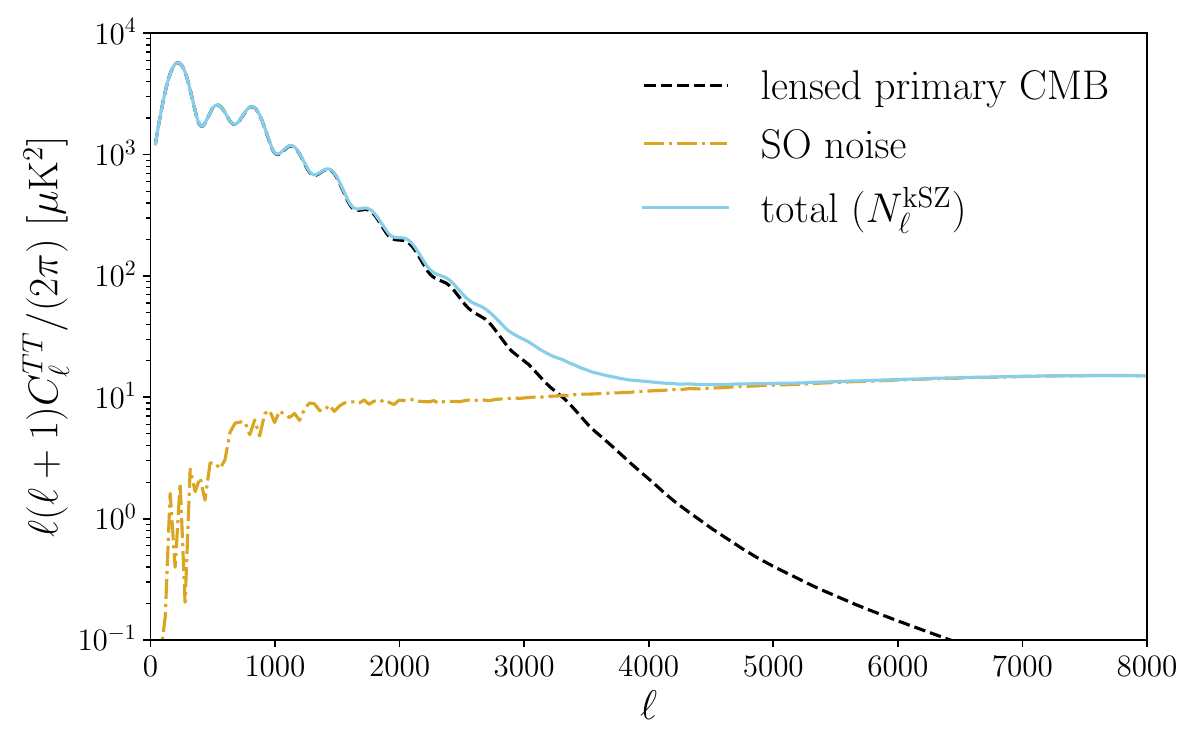}
    \caption{Primary CMB (black dashed) and SO post-component separation noise (orange dot-dashed) assuming goal sensitivity and component separation via ILC method from Ref.~\cite{SOnoise}, scaled by $\approx0.67$ to estimate the enhanced SO noise from the upgrades to SO LAT \cite{SOnoise_enhanced}. The sum of the two power spectra is the total noise in a kSZ measurement (blue solid). Note that all power spectra in this plot include a Gaussian beam with $\Theta_{\rm FWHM}=1.6$ arcmin to account for the angular resolution of SO, and the power spectra are plotted in CMB temperature units.}
    \label{fig:kSZ_noise}
\end{figure}

The noise in a kSZ measurement consists of the primary CMB, the residual foregrounds from imperfect component separation of the CMB signal, and the instrumental noise. Additionally, obtaining an electron density constraint from kSZ requires knowing the LOS electron velocities ($v_{e}$), which are commonly estimated using the galaxy overdensity data and continuity equation (e.g., \cite{Hadzhiyska2024vel_r, cap2021, Hadzhiyska2025, Hadzhiyska2026, Qu2026}). To incorporate the uncertainty from the velocity estimation, we need to scale the noise by the cross-correlation coefficient between true velocities $v^{\rm true}$ and the ones estimated from galaxy overdensity data, commonly referred to as `reconstructed' velocities, $v^{\rm rec}$. We can write the total kSZ noise power spectrum, $\tilde{N}_{\ell}^{\rm kSZ}$, scaled to account for imperfect reconstruction of velocities and converted to $\tau$, as the following:
\begin{equation}\label{eq:ksz_noise}
    \tilde{N}_{\ell}^{\rm kSZ}=\frac{A^{2}_{\rm kSZ}}{r^{2}}N_{\ell}^{\rm kSZ}=\frac{A^{2}_{\rm kSZ}}{r^{2}}\left(C_{\ell}^{TT}+N_{\ell}^{TT}\right),
\end{equation}
\noindent where
\begin{equation}
    r=\frac{\langle v^{\rm true}v^{\rm rec} \rangle}{v^{\rm true}_{\rm rms}v^{\rm rec}_{\rm rms}}\quad \mathrm{and} \quad A_{\rm kSZ}=\frac{1}{T_{\rm CMB}v^{\rm true}_{\rm rms}/c}
\end{equation}
$r$ is the cross-correlation coefficient between the true velocities and the reconstructed velocities. $v^{\rm true}_{\rm rms}$ and $v^{\rm rec}_{\rm rms}$ are the root mean square (rms) of $v^{\rm true}$ and $v^{\rm rec}$, respectively. In this paper, we use $r=0.65$ unless stated otherwise (i.e., assuming a cross-correlation coefficient from spectroscopic redshifts \cite{Hadzhiyska2024vel_r}). $A_{\rm kSZ}$ is the constant factor needed to convert from the CMB temperature units of $N_{\ell}^{\rm kSZ}$ to the units of $\tau$ (see also Sec.~\ref{sec:theory_fourier} and Sec.~\ref{sec:theory_real}). 
Throughout this paper, we will use $v^{\rm true}_{\rm rms}/c=0.001$ for direct comparison to the results presented in previous papers \citetalias{Hadzhiyska2026,Qu2026}. $N_{\ell}^{\rm kSZ}$ includes the (lensed) CMB primary temperature fluctuations power spectrum ($C_{\ell}^{TT}$) 
and the CMB temperature noise power spectrum ($N_{\ell}^{TT}$), which is the sum of both instrumental noise and the residual foregrounds in the CMB temperature maps (see Fig.~\ref{fig:kSZ_noise}).

We use \verb|CAMB|\footnote{\url{https://camb.info/}}\cite{Lewis2000} to compute lensed $C_{\ell}^{TT}$. For $N_{\ell}^{TT}$, we use the noise forecasted for the Simons Observatory.\footnote{\url{https://github.com/simonsobs/so_noise_models/}} In particular, we use the post-component separation noise power spectrum computed using the standard internal linear combination (ILC) method assuming goal sensitivity level and $f_{\rm sky}=0.4$ (more details can be found in Ref. \cite{SOnoise}). Finally, we multiply $N_{\ell}^{TT}$ by a factor of $\frac{1}{1.5}\approx0.67$ to simulate approximately the enhanced SO Large Aperture Telescope (LAT) noise \cite{SOnoise_enhanced} compared to the goal noise power spectra that we use from Ref.~\cite{SOnoise}. 

\subsection{FRB DM}

The pulses of fast radio bursts (FRBs) are dispersed by ionized gas along the line of sight, whose frequency-dependent group velocity causes lower-frequency radio waves to arrive later than higher-frequency waves. The delay in the detection of the highest and lowest frequency photons from an FRB burst is directly proportional to what is known as dispersion measure (DM), which in the rest-frame of an observer can be defined as: 
\begin{equation}
    \mathrm{DM}=\int_{\rm LOS} dl\, n_{e}(l).
\end{equation}

\noindent The total DM observed at $z=0$ of an extragalactic FRB consists of the cosmological (`cosmic') contribution from the LOS halos and the intergalactic medium (IGM), the DM from the host galaxy at $z=z_{\rm host}$, and the DM from the Milky Way (MW):

\begin{equation}\label{eq:DM_terms}
    \mathrm{DM}(\hat{\bm{n}}, z_{\rm host})=\mathrm{DM}_{\rm MW}(\hat{\bm{n}})+\mathrm{DM}_{\rm cosmic}(\hat{\bm{n}}, z_{\rm host})+\frac{\mathrm{DM}_{\rm host}'}{1+z_{\rm host}}
\end{equation}

\noindent where 
\begin{equation}\label{eq:DM_def}
\begin{split}
    \mathrm{DM}_{\rm cosmic}(\hat{\bm{n}}, z_{\rm host})=\int^{l(z_{\rm host})}dl\frac{n_{e}(\hat{\bm{n}}, l)}{1+z(l)}\\
    =\int^{\chi_{\rm host}}d\chi \frac{n_{e,0}(\hat{\bm{n}})}{a(\chi)}
\end{split}
\end{equation}

\noindent Since we are not considering DM in the rest frame of the observer in DM$_{\rm cosmic}$, we need $(1+z)$ to properly incorporate the time dilation and redshifting of photons as they travel from $z_{\rm host}$ to the observer at $z_{\rm obs}=0$ \cite{Deng2014, Inoue2004, Ioka2003}. Note that DM$_{\rm host}'$ is in the rest frame of the host galaxy and, thus, the redshift-dependent factor appears in Eq.~\ref{eq:DM_terms}. In the same way as kSZ, FRB DM varies between different sightlines due to the inhomogeneity of the electron distribution in the Milky Way and due to the large-scale structure's contribution to DM. 

The error associated with an FRB DM measurement will also include contributions from all the terms in Eq.~\ref{eq:DM_terms}. Typically, DM$_{\rm MW}$ can be modeled and subtracted so the uncertainty associated with the MW contribution is subdominant \cite{Cordes2002, Cordes2003, Connor2025, Sharma2025}. 
Therefore, we will neglect this term completely and assume that we only measure DM$_{\rm cosmic}$ plus DM$_{\rm host}$. For simplicity, we will not differentiate the noise terms from the cosmological or host DM contributions but instead consider the total variance:
\begin{equation}
    \sigma_{\rm FRB}^{2}=\sigma_{\rm cosmic}^{2}+\frac{\sigma_{\rm host}^{2}}{(1+z_{\rm host})^{2}}.
\end{equation}

$\sigma_{\rm host}$ is $\sim$ one - few $\times$ 100 pc/cm$^{3}$ \cite{Sharma2025, Connor2025}\cite{Ralfinprep}. In the forecasts, we consider only FRBs, which are located at redshifts that are higher than those of the galaxies.\footnote{Thus, we assume that neither BGS nor LRG samples contain FRB host galaxies.} In particular, we will assume FRB samples with $z_{\rm host}>0.6$ or $z_{\rm host}>1.2$ for BGS and LRG cross-correlations, respectively. Thus, $\sigma_{\rm host}^{2}$ is suppressed by a factor of $\sim2.6$ or $\sim4.8$. We note, however, that there is a possibility that host DM is not suppressed with redshift at all but is instead evolving with redshift \cite{Ralfinprep}.

Even though cosmological DM is our signal of interest, we need to include $\sigma_{\rm cosmic}^{2}$ term because we are sampling the true signal with a finite number of FRB sightlines. $\sigma_{\rm cosmic}^{2}=\frac{1}{2\pi}\int d\ell \ell C_{\ell}^{\mathcal{D}\mathcal{D}}$, where $C_{\ell}^{\mathcal{D}\mathcal{D}}$ is the DM angular auto-power spectrum, which in principle only contains the ``cosmic'' component. Note that we define $C_{\ell}^{\mathcal{D}\mathcal{D}}$ in Sec.~\ref{sec:theory_fourier} as a power spectrum of FRB DM after subtracting their mean value at each redshift, which is only possible for localized FRBs. Power spectra measured from unlocalized FRBs have extra noise from knowing only the mean computed from the FRB catalog rather than at each redshift \cite{Wayland2026Macquart}. We take $\sigma_{\rm cosmic}$ to also be $O(100)$ pc/cm$^{3}$ or a few, since the exact variance in FRB DM is currently uncertain given small present-day samples of localized FRBs, and obtaining the cosmic component from simply integrating $C_{\ell}^{\mathcal{D}\mathcal{D}}$ depends on the details of the electron distribution modeling. We note though that $\sigma_{\rm cosmic}$ is expected to increase with redshift.

To investigate both optimistic and pessimistic scenarios for FRBs, we report forecasts for several different levels of total noise: $\sigma_{\rm FRB}=100/200/300$ pc/cm$^{3}$. The lowest value is more appropriate for low-redshift FRBs (where the cosmic contribution is low), while the higher values are more appropriate for high-redshift FRBs.

The shot noise contribution to the FRB noise power spectrum, $N^{\mathcal{D}}$, converted to units of $\tau$, is given by:
\begin{equation}\label{eq:NDM}
\begin{split}
    N^{\mathcal{D}}=\sigma_{T}^{2}\frac{\sigma_{\rm FRB}^{2}}{n_{\rm FRB}^{\rm 2D}},\\ \mathrm{where} \quad n_{\rm FRB}^{\rm 2D}= \frac{\mathrm{\tilde{N}}_{\rm FRB}^{\rm tot}}{A_{\rm survey}}
\end{split}
\end{equation}

\noindent Here, $\sigma_{T}$ factor is needed to convert from FRB DM to $\tau$ units.\footnote{DM and $\tau$ additionally differ by $(1+z)$ in the LOS integral. We account for this difference by considering FRB cross-correlations with a weighted galaxy field as described in Sec.~\ref{sec:theory_fourier}.} $n_{\rm FRB}^{\rm 2D}$ is the FRB number density per steradian, which is the total number of observed FRBs at redshifts above the galaxies, $\tilde{\rm N}^{\rm tot}_{\rm FRB}$, divided by the survey area, $A_{\rm survey}=4\pi f_{\rm sky}$. For the FRB redshift distribution, we follow Refs.~\cite{Sharma2025, Wayland2026} and assume 
\begin{equation}\label{eq:FRB_dndz}
    d\mathrm{N}_{\rm FRB}/dz\propto z^{2} e^{-\alpha z}
\end{equation}

\noindent where $\alpha=3.5$. The redshift distribution accounts for the lower observing efficiency of FRBs at higher redshifts. We can then compute the number of FRBs above redshift $z_{\rm min}$ as  
\begin{equation}
    \tilde{\rm N}^{\rm tot}_{\rm FRB}=\mathrm{N}^{\rm tot}_{\rm FRB}\frac{\int_{z_{\rm min}}^{\infty} dz\, d\mathrm{N}_{\rm FRB}/dz}{\int^{\infty}_{0} dz\, d\mathrm{N}_{\rm FRB}/dz}
\end{equation}
\noindent where $z_{\rm min}=0.6, 1.2$ for BGS and LRG forecasts, respectively, and the FRB redshift distribution is integrated to $z_{\rm max}=3$, in practice. N$^{\rm tot}_{\rm FRB}$ is the total number of localized FRBs, that overlap with the galaxy sample. Since N$^{\rm tot}_{\rm FRB}$ numbers that we use are futuristic and approximate, we will assume the same $f_{\rm sky}$ overlap between FRBs and DESI-like galaxies as between the galaxies and the SO footprint, for simplicity. For reference, given N$^{\rm tot}_{\rm FRB}=10^{2}$, $\tilde{\rm N}^{\rm tot}_{\rm FRB}\approx 65 (21)$ for $z_{\rm min}=0.6(1.2)$. In this work we consider N$^{\rm tot}_{\rm FRB}=10^{2}/10^{3}/10^{4}/10^{5}$, with the lowest number corresponding to present-day samples and highest to those we expect in the future from surveys such as DSA~\cite{DSA2019, DSA2026}. 

\section{Fourier Space Theory}\label{sec:theory_fourier}

Real-space kSZ stacking analyses are easy to interpret with respect to physical quantities. However, at large apertures, the data points are highly correlated, rendering the direct interpretation of measurements more challenging. 
Moreover, when there is considerable overlap between filters, analytical treatment becomes approximate, while a full computation of the covariance matrix requires realistic simulations. 
Treating the problem in Fourier space avoids both issues and returns measurements as a function of harmonic variables $\ell$s, which are approximately independent, with the (diagonal) covariance matrix straightforward to calculate. Thus, in this work we also compute forecasts in Fourier space. 

Harmonic-space estimators for cross-correlations between kSZ and galaxies have only recently been developed and applied to data \cite{Harscouet2025, Hadzhiyska2026, Qu2026}. The measurement is a cross-power spectrum between a projected momentum map, $\hat{\pi}$, derived from reconstructed galaxy velocities, $v^{\rm rec}$, and a CMB temperature map, which is related to the $\tau$-galaxy cross-power spectrum, $C_{\ell}^{\tau g}$, as follows: 
\begin{equation}
    C_{\ell}^{\hat{\pi}\times T}=-rT_{\rm CMB}\frac{v_{\rm rms}^{\rm true}}{c}\frac{v_{\rm rms}^{\rm rec}}{c}C_{\ell}^{\tau g}
\end{equation}

In this paper, we neglect any direct modeling associated with the velocity signal and instead only incorporate it in the kSZ noise as described in Sec.~\ref{sec:signals}. Thus, in the sections below we simply outline the angular cross-power spectra of the projected optical depth from
kSZ and FRB DM, and the galaxy fields. 

In the Limber approximation \cite{Limber1954,Loverde2008}, we can write the angular power spectra of projected fields, denoted with $i$ and $j$, as the following:

\begin{equation}\label{eq:limberCl}
    C_{\ell}^{ij}=\int\frac{dz}{\chi^2(z)}\frac{H(z)}{c}W_{i}(z)W_{j}(z)P_{ij}\left(k_{\ell}(z), z\right)
\end{equation}

\noindent where $k$ is the Fourier wavenumber, $k_{\ell}(z)=\frac{\ell+1/2}{\chi(z)}$, $P_{ij}$ is the 3-D power spectrum of the signals (i.e., here, electrons and galaxies), and $W_{i/j}$ are the corresponding projection kernels. 

To model the 3-D power spectra, we use a halo-model approach \cite{CooraySheth2002}. Within the halo model, $P_{ij}$ comprises of the 1-halo and 2-halo terms, which correspond to correlations within individual halos and between halos, respectively. They are generally given by:

\begin{equation}
    \begin{split}
        P_{ij}(k,z)=P^{1h}_{ij}+P^{2h}_{ij}\\
        P_{ij}^{1h}(k,z)=\int dMn(M,z)u_{i}(k|M,z)u_{j}(k|M,z)\\
        P_{ij}^{2h}(k,z)=\left[\int dM n(M,z)b(M,z)u_{i}(k|M,z)\right]\\
        \times\left[\int dM n(M,z)b(M,z)u_{j}(k|M,z)\right]P_{\rm lin}(k,z)
    \end{split}
\end{equation}
where $n(M,z)$ is the halo mass function, $b(M,z)$ is the halo bias, $u_{i/j}(k|M,z)$ are the Fourier transforms of the halo profiles for signals $i/j$, and $P_{\rm lin}(k,z)$ is the linear matter power spectrum. 

In this paper, we model all the power spectra using \verb|HMVEC|, with cosmological quantities computed internally using \verb|CAMB|.\footnote{\url{https://github.com/simonsobs/hmvec}, version here: \url{https://github.com/asabyr/hmvec}} We use the halo mass function and halo bias from Tinker et al. 2010 \cite{Tinker2010}, and virial mass and radii definitions throughout this work, utilizing the concentration-mass relation from Duffy et al. 2008 \cite{Duffy2008} to convert between the different mass definition in the electron profiles (see below). Note that we simply use the halo mass function and bias fit and defined for the spherical overdensity mass, $M_{200m}$, as the mass enclosed within radius $R_{200m}$, where the density is 200 times the mean density. 
Finally, in practice, all $P_{ij}^{1h}(k,z)$ include a damping term and $P_{ij}^{2h}(k,z)$ have consistency relations subtracted to ensure that $P_{ij}(k,z)\simeq P^{2h}_{ij}(k,z)\simeq b_{i}b_{j}P_{\rm lin}(k,z)$ at large scales, where $b_{i/j}$ are the tracer biases with respect to matter. 

We integrate the 3-D power spectra between $M_{\rm min}=10^{7}M_{\odot}$ and $M_{\rm max}=5\times10^{14}M_{\odot}$. The maximum mass cut is motivated by cluster masks, which are applied in analyses to remove nearby massive clusters from the data. We set $z_{\rm min}=0.005 (0.08)$ for LRG(BGS) signals, respectively. We compute all cross- and auto-power spectra in 50 log-spaced bins between $\ell_{\rm min}=2$ and $\ell_{\rm max}=8000$.

\subsection{Galaxies}
To model the galaxy 3-D power spectra, $P_{gg}$, we use the halo occupation distribution (HOD) framework \cite{Berlind2002}. We refer the reader to Appendix 3 of Ref. \cite{Smith2018} for the details of the \verb|HMVEC| $P_{gg}$ implementation. We also summarize the key details in Appendix ~\ref{app:Pij}. 

In brief, we use an abundance matching HOD, where we compute $P_{gg}$ for a given sample by specifying comoving galaxy number densities at each redshift. To compute DESI-like BGS and LRG galaxy power spectra, we approximate their comoving number densities to be Gaussian: $n^{\rm 3D}_{g,c}(z)=A_{g}\exp{(-\frac{(z-\mu_{z})^{2}}{2\sigma_{z}^{2}})}$, where we choose amplitude $A_{g}$, mean redshift $\mu_{z}$, and standard deviation $\sigma_{z}$ to match roughly the BGS Bright sample in Ref.~\cite{Hahn2023} and LRG sample in Ref.~\cite{Zhou2023}. For BGS, we use $\{A_{g}^{\rm BGS}, \mu_{z}^{\rm BGS}, \sigma^{\rm BGS}\}=\{10^{-2}\mathrm{Mpc}^{-3}, 0, 0.15\}$ and for LRGs, we set $\{A_{g}^{\rm LRG}, \mu_{z}^{\rm LRG}, \sigma^{\rm LRG}\}=\{2\times10^{-4}\mathrm{Mpc}^{-3}, 0.6, 0.2\}$. 

The standard galaxy auto-power spectra can then be computed as:
\begin{equation}
\begin{split}
    C_{\ell}^{gg}=\int\frac{dz}{\chi^{2}(z)}\frac{H(z)}{c}W_{g}^{2}(z)P_{gg}\left(k_{\ell}(z), z\right)\\
    W_{g}(z)=p_{g}(z)
\end{split}
\end{equation}
\noindent where $p_{g}(z)\equiv\frac{n_{g}(z)}{\int dz n_{g}(z)}$ is the normalized redshift distribution of a given galaxy sample and $n_{g}(z)\equiv d\mathrm{N_{g}}/dz/d\Omega$ is the unnormalized redshift distribution computed from the comoving densities, where $d\Omega$ is the solid angle. The noise for $C_{\ell}^{gg}$ is simply the galaxy shot noise:
\begin{equation}
    N^{g}=\frac{\int dz n_{g}(z)}{\left(\int dz n_{g}(z)\right)^{2}}=\frac{1}{n_{g}^{\rm 2D}}
\end{equation}

Now, in this work, we will also consider an auto-power spectrum of a weighted galaxy field. In addition to the redshift distribution kernel $W_{g}(z)$, we will weight the galaxies with a redshift-dependent weight, $w(z)$. Assuming we simply weight the galaxies with $w(z)$, while computing the overdensity field with respect to the unweighted galaxy field, we can write the weighted angular power spectrum, $\tilde{C}_{\ell}^{gg}$, as follows:

\begin{equation}
\begin{split}
    \tilde{C}_{\ell}^{gg}=\int\frac{dz}{\chi^{2}(z)}\frac{H(z)}{c}\tilde{W}_{g}^{2}(z)P_{gg}\left(k_{\ell}(z), z\right)\\
    \tilde{W}_{g}=p_{g}(z)w(z)\\
    w(z)=1+z
\end{split}
\end{equation}

The shot noise of a weighted galaxy spectrum is given by (see e.g., Appendix A in Ref.~\cite{Ferraro2022}):

\begin{equation}
    \tilde{N}^{g}=\frac{\int dz n_{g}(z)w^2(z)}{\left(\int dz n_{g}(z)\right)^{2}}=\frac{1}{(n_{g}^{\rm 2D})^{2}}\int dz n_{g}(z)w^2(z)
\end{equation}

We consider the weighted galaxy power spectrum to compare the optical depth-galaxy cross-power spectra between kSZ and FRB DM directly. Since FRB DM has an extra factor of $(1+z)$ in its definition compared to kSZ and $\tau$ (see Eq. \ref{eq:ksz_def} and Eq. \ref{eq:DM_def}), weighting galaxies by this extra factor can allow us to directly compare the forecasts for the two cross-power spectra as explained in the next sections. 

\subsection{kSZ and DM}

To model the electron 3-D power spectra, $P_{ee}$, we need a prescription for the electron distribution within each halo. In this work, we use an electron profile fitting function calibrated on simulations from Battaglia et al. 2016 \cite{Battaglia2016}. Since the baryon distribution is more extended compared to matter, we set the maximum radial cutoff for the electron profiles to be $r_{\rm max}=2R_{\rm vir}$ (see Appendix~\ref{app:Pij} for the $P_{ee}$ expressions). We can write the $\tau$ auto-power spectra from kSZ, $C_{\ell}^{\rm kSZkSZ}$, as:

\begin{equation}
    \begin{split}
    C_{\ell}^{\rm kSZkSZ}=\int\frac{dz}{\chi^{2}(z)}\frac{H(z)}{c}W_{\rm kSZ}^{2}(z)P_{ee}\left(k_{\ell}(z), z\right)\\
    W_{\rm kSZ}(z)=\frac{c}{H(z)}\sigma_{\rm T}(1+z)^{2}\bar{n}_{e,0}
\end{split}
\end{equation}

\noindent where the projection kernel can be obtained from $\tau$ and kSZ definitions in Eq.~\ref{eq:tau} and Eq.~\ref{eq:ksz_def}. We follow Ref.~\cite{Bolliet2023kSZ} and define $\bar{n}_{e,0}$, the electron density today, as:
\begin{equation}
    \bar{n}_{e,0}=\frac{f_{\rm free} \Omega_{b}\rho_{\rm crit,0}}{\mu_{e}m_{u}},
\end{equation}
\noindent where $\rho_{\rm crit,0}$ is the critical density today, $m_{u}$ is the atomic mass unit, and $\Omega_{b}$ is the baryon density today. We make an assumption that all gas is ionized ($f_{\rm free}=1$), which is a good approximation for low redshifts. $\mu_{e}$ is the mean molecular weight per electron defined as $\mu_{e}=(y_{\rm H}X_{\rm H}+y_{\rm He}\frac{1}{2}Y_{\rm He})^{-1}$, where $Y_{\rm He}=0.2454$ is the helium mass fraction, $X_{\rm H}=1-Y_{\rm He}$ is the Hydrogen mass fraction, and $y_{\rm H}$ and $y_{\rm He}$ are Hydrogen and Helium ionization fractions, respectively. For a fully ionized gas then $\mu_{e}=(1-Y_{He}/2)^{-1}$. Again following Ref.~\cite{Bolliet2023kSZ}, we integrate the kSZ power spectra to $z_{\rm max}=3$ to avoid extrapolating the halo mass function and profiles to higher redshifts. In practice, $C_{\ell}^{\rm kSZkSZ}$ is very small compared to $N^{\rm kSZ}_{\ell}$ and has negligible effect on the Fourier-space forecasts (see Fig.~\ref{fig:fourier_cls_noise} and Sec.~\ref{sec:results_fourier}).

We can define the $\tau$ auto-power spectra from DM in a similar way:

\begin{equation}
\begin{split}
    C_{\ell}^{\mathcal{D}\mathcal{D}}=\int\frac{dz}{\chi^{2}(z)}\frac{H(z)}{c}W_{\mathcal{D}}^{2}(z)P_{ee}\left(k_{\ell}(z), z\right)\\
    W_{\mathcal{D}}(z)=\frac{c}{H(z)}\sigma_{\rm T}(1+z)\bar{n}_{e,0}\\
\end{split}
\end{equation}

\noindent where again, the FRB DM redshift kernel is given via its definition in Eq. ~\ref{eq:DM_def}. We take a simplified assumption in modeling the power spectra that all FRBs are located at a single redshift higher than the distribution of the galaxy sample. Thus, we simply integrate the above power spectra to $z_{\rm max} = 0.6, 1.2$ for BGS and LRG forecasts. We have checked that including an additional redshift distribution for FRB sources (e.g., the one defined in Eq.~\ref{eq:FRB_dndz}) and used in, for example, Refs. \cite{Sharma2025, Wayland2026} has a small effect on our power spectra. For simplicity and direct comparison to kSZ, we do not include it in our modeling. 

\subsection{Cross-power spectra and forecasts}
Finally, we can write the angular cross-power spectra as:
\begin{equation}
    \begin{split}
        C_{\ell}^{\mathrm{kSZ}g}=\int\frac{dz}{\chi^{2}(z)}\frac{H(z)}{c}W_{\rm kSZ}(z)W_{g}(z)P_{eg}\left(k_{\ell}(z), z\right)\\
    C_{\ell}^{\mathcal{D}g}=\int\frac{dz}{\chi^{2}(z)}\frac{H(z)}{c}W_{\mathcal{D}}(z)W_{g}(z)P_{eg}\left(k_{\ell}(z), z\right)
    \end{split}
\end{equation}
As previously pointed out, kSZ and FRB DM $\tau$ kernels differ by a factor of $(1+z)$. To compare the two cross-power spectra directly, we consider the cross-power spectrum between $\tau$ from FRB DM and the weighted galaxy field, $\tilde{C}_{\ell}^{\mathcal{D}g}$:
\begin{equation}
    \tilde{C}_{\ell}^{\mathcal{D}g}=\int\frac{dz}{\chi^{2}(z)}\frac{H(z)}{c}W_{\mathcal{D}}(z)\tilde{W}_{g}(z)P_{eg}\left(k_{\ell}(z), z\right)\\
\end{equation}
This then gives the same cross-power spectrum as $C_{\ell}^{\mathrm{kSZ}g}$. For simplicity, we will use $C_{\ell}^{\tau g}$ from here onward to refer to both $C_{\ell}^{\mathrm{kSZ}g}$ and $\tilde{C}_{\ell}^{\mathcal{D}g}$ since the two are equivalent in our set-up where we do not include FRB redshift distribution in the power spectra modeling. To compute a forecast on $C_{\ell}^{\tau g}$ from future kSZ and FRB measurements, we can use a Gaussian covariance and Knox approximation \cite{Knox1995}: 
\begin{equation}\label{eq:knox}
\begin{split}
        \mathrm{Cov}(C_{\ell}^{ij},C_{\ell'}^{kl})=\frac{\delta_{\ell\ell'}}{(2\ell+1)\Delta\ell f_{\rm sky}}\left[\hat{C}_{\ell}^{ik}\hat{C}_{\ell'}^{jl}+\hat{C}_{\ell}^{il}\hat{C}_{\ell'}^{jk}\right]\\
        \hat{C}_{\ell}^{ij}=C^{ij}_{\ell}+\delta_{ij}N_{\ell}^{i}
\end{split}
\end{equation}
\noindent Here, $\delta_{ij}$ is the Kronecker delta function, $\hat{C_{\ell}}$ denotes the observed power spectra, which combines both theoretical signal and noise, and $\Delta\ell$ is the bin width over which the multipoles are averaged. We can then write the $C_{\ell}^{\tau g}$ variance from kSZ and FRB DM as \footnote{We checked that integrating over multipoles instead of using $\Delta\ell$ has a small effect on the variance (up to $\sim10\%$ difference).}:

\begin{equation}\label{eq:fourier_forecast}
\begin{split}
    \sigma^{2}_{\mathrm{kSZ} g}({\ell})=\frac{1}{(2\ell+1)\Delta \ell f_{\rm sky}}\\
    \times\left[(b_{\ell}C_{\ell}^{\mathrm{kSZ}g})^{2}+(C_{\ell}^{gg}+N^{g})(b_{\ell}^{2}C_{\ell}^{\mathrm{kSZ}\mathrm{kSZ}}+b_{\ell}^{2}\tilde{N}_{\ell}^{\mathrm{kSZ}})\right]\\
    \sigma_{\mathcal{D}g}^{2}({\ell})=\frac{1}{(2\ell+1)\Delta \ell f_{\rm sky}}\\ \times \left[(b_{\ell}\tilde{C}_{\ell}^{\mathcal{D}g})^{2}+(\tilde{C}_{\ell}^{gg}+\tilde{N^{g}})(b_{\ell}^{2}C_{\ell}^{\mathcal{D}\mathcal{D}}+b_{\ell}^{2}N^{\mathcal{D}})\right]
\end{split}
\end{equation}
In practice, $C_{\ell}^{\mathrm{kSZ} g}$,$\tilde{C}_{\ell}^{\mathcal{D} g}$, $C_{\ell}^{\mathrm{kSZ}\mathrm{kSZ}}$, and $C_{\ell}^{\mathcal{D}\mathcal{D}}$ contribute minimally (see Fig.~\ref{fig:fourier_cls_noise} and Fig.~\ref{fig:fourier_cls_DM} and Sec.~\ref{sec:results_fourier}). $b_{\ell}^{2}=e^{-\ell(\ell+1)\sigma_{\rm SO}^{2}}$ is the Gaussian beam where $\sigma_{\rm SO}=\frac{\Theta_{\rm FWHM, SO}}{2\sqrt{2\ln(2)}}$ and $\Theta_{\rm FWHM, SO}=1.6$ arcmin. Note that we consider beam-convolved CMB and FRB DM maps for direct comparisons with existing constraints. 

\section{Real Space Theory}\label{sec:theory_real}
Following Refs. \cite{Battaglia2017error_eq, cap2021,Hadzhiyska2025}, we define a CAP-filtered measurement with an aperture radius $\theta_{d}$ from a sky signal $Y$ as:
\begin{equation}\label{eq:cap_def}
   \mathcal{Y}(\theta_{d}) = \int d^{2}\theta Y(\theta)\Psi_{\theta_{d}}(\theta)
\end{equation}
\noindent Here, $\theta$ is the radial distance from the center of the filter and $\Psi_{\theta_{d}}(\theta)$ is the CAP filter:
\begin{equation}\label{eq:cap_filter}
    \Psi_{\theta_{d}}(\theta)=
    \begin{cases}
        1 & \theta<\theta_{d}\\
        -1 & \theta_{d} \leq \theta < \sqrt{2}\theta_{d}\\
        0 & \mathrm{otherwise}
    \end{cases},
\end{equation}

which translates to adding the signal within a disk of radius $\theta_{d}$ and subtracting the signal inside a ring of the same area around it. The units of the CAP-filtered measurement are then the units of the signal times the units of $\theta_{d}$ squared. Here we focus on the CAP filter because it has been widely used in stacking analyses, is simple to use, and allows effective subtraction of the background signal. 

Since we only consider small $\theta_{d}$ ($<15$ arcmin), we will work in a flat-sky approximation. In 2D Fourier space, denoted with a tilde, the CAP filter as a function of the multipole moment $\ell$ is the following:

\begin{equation}
\begin{split}
    \tilde{\Psi}_{\theta_{d}}(\ell)=\frac{4\pi}{\ell}\theta_{d}J_{1}(\theta_{d}\ell)-\frac{2\pi\theta_{d}\sqrt{2}}{\ell}J_{1}(\sqrt{2}\theta_{d}\ell) 
\end{split}   
\end{equation}

\noindent where $J_{1}$ is a Bessel function of the first kind and order 1.

We can forecast an error on $\mathcal{Y}$ for a single CAP-filter measurement as follows (e.g., \cite{Battaglia2017error_eq, FerraroHensley2014}):

\begin{equation}\label{eq:cap_err}
\begin{split}
    \mathrm{Cov}(\mathcal{Y}(\theta_{d}),  \mathcal{Y}(\theta_{d}'))
    =\int\frac{d^{2}\ell}{(2\pi)^{2}}\tilde{\Psi}^{*}_{\theta_{d}}(\ell)\tilde{\Psi}_{\theta^{'}_{d}}(\ell)\hat{C}_{\ell}^{YY}\Rightarrow\\
    \sigma^{2}_{Y, (1)}(\theta_d)=\int\frac{d\ell}{2\pi}\ell\tilde{\Psi}_{\theta_{d}}^{2}(\ell)\hat{C}_{\ell}^{YY}
\end{split}
\end{equation}
\noindent where $\hat{C}_{\ell}^{YY}$ is the observed power spectrum defined earlier in Eq.~\ref{eq:knox}, which includes both signal and noise, and we use subscript $(1)$ to denote an error on a single CAP measurement. 

In the next sections, we will outline precisely Eq. ~\ref{eq:cap_err} for kSZ and FRB DM. We note that while in figures we often show the diagonal component of the covariance, the filters with large apertures are highly correlated and, thus, the full covariance matrix should always be used for any inference (see CAP-filter correlation matrices in Fig.~\ref{fig:corr}). 

For self-consistency, we compute the real-space signal using the cross-power spectrum defined in Sec.~\ref{sec:theory_fourier} \cite{Harscouet2025, Qu2026}:
\begin{equation}\label{eq:real_profile}
    \hat{\tau}_{\rm CAP}(\theta_d)=\int \frac{d\ell}{2\pi}\ell\tilde{\Psi}_{\theta_d}(\ell)b_{\ell}C^{\tau g}_{\ell}
\end{equation}
\subsubsection{kSZ}

Given the definition of the kSZ effect in Eq. ~\ref{eq:ksz_def}, we can write an expression for the kSZ effect from a single isolated galaxy moving with a radial velocity $v_r$, assuming that the bulk velocity is constant over the spatial extent of the galaxy:
\begin{equation}
    \frac{\Delta T_{\rm kSZ}}{T_{\rm CMB}}=-\tau_{g}\frac{v_{r}}{c}.
    \label{eq:onegal}
\end{equation}
\noindent where $\tau_{g}$ is the optical depth of the host halo for a given galaxy.

To obtain a mean gas density profile from a stacked CAP-filtered kSZ measurement, the CMB temperature maps are weighted by an estimate of the peculiar velocity, $v^{\rm rec}$. The weighting by velocities is needed since the LOS electron velocities are equally likely to be in the direction towards and away from the observer and, thus, the kSZ signal would otherwise cancel out. The CAP-filtered stacked mean kSZ estimate (denoted with a hat) can then be obtained via the following:

\begin{equation}
    \hat{T}_{\rm kSZ}(\theta_{d})=-\frac{1}{r}\frac{v_{\rm rms}^{\rm rec}}{c}\frac{\sum_{i}\mathcal{T}_{i}(\theta_{d})(v_{i}^{\rm rec}/c)}{\sum_{i}(v_{i}^{\rm rec}/c)^{2}}
\end{equation}
where $\mathcal{T}_i(\theta_{d})$ is the CAP-filtered CMB temperature map, $i$ denotes each galaxy in the stacking, and $r$ is the cross-correlation coefficient between the true velocities and the reconstructed velocities defined earlier, which is needed to remove bias from the kSZ measurement since  $\mathcal{T}_i(\theta_{d})$ includes $v^{\rm true}$, while the weighting is done using $v^{\rm rec}$. Using Eq.~\ref{eq:onegal}, we can write an estimator for the CAP-filtered mean optical depth $\hat{\tau}_{\rm CAP}$:

\begin{equation}
    \hat{\tau}_{\rm CAP}(\theta_d) = \frac{\hat{T}_{\rm kSZ}(\theta_d)}{T_{\rm CMB}}\frac{c}{v_{\rm rms}^{\rm true}}
\end{equation}

Using Eq.~\ref{eq:cap_err}, we can write the error on $\hat{\tau}_{\rm CAP}$ from the kSZ effect centered on a single galaxy as:
\begin{equation}\label{eq:ksz_error_one}
\begin{split}
    \sigma_{\rm kSZ, (1)}^{2}(\theta_{d})=\int\frac{d\ell}{2\pi} \ell \ \tilde{\Psi}^{2}_{\theta_{d}}(\ell)b_{\ell}^{2}(C^{\rm kSZkSZ}_{\ell}+\tilde{N}_{\ell}^{\rm kSZ})\\
\end{split}
\end{equation}
In practice, $C^{\rm kSZ}_{\ell}+\tilde{N}_{\ell}^{\rm kSZ}\approx \tilde{N}_{\ell}^{\rm kSZ}$ (see Fig.~\ref{fig:fourier_cls_noise}). We integrate Eq.~\ref{eq:ksz_error_one} between $\ell_{\rm min}=40$ and $\ell_{\rm max}=15000$. The maximum cut corresponds to a pixel width of $\sim0.7$ arcmin. The SO noise power spectrum is given for $\ell=40-7979$, so we extrapolate the total noise power spectrum at higher $\ell$. We also extrapolate the signal power spectra at $\ell>8000$. We have checked that the $\ell_{\rm min}$ cutoff has a negligible effect compared to integrating from $\ell=2$. 

The error on $\tau_{\rm CAP}$ from a stacked kSZ measurement, taking into account galaxy clustering and noise, is obtained by integrating the Gaussian covariance over multipoles in Eq.~\ref{eq:fourier_forecast} (see e.g., \cite{Harscouet2025}):

\begin{equation}\label{eq:ksz_err_Ngal}
\begin{split}
    \sigma_{\rm kSZ}^{2}(\theta_{d})=\frac{1}{A_{\rm survey}}\int\frac{d\ell}{2\pi} \ell \ \tilde{\Psi}^{2}_{\theta_{d}}(\ell)b_{\ell}^{2} \\ \times\left[(C_{\ell}^{\rm kSZkSZ}+\tilde{N}_{\ell}^{\rm kSZ})(C_{\ell}^{gg}+N^{g})+(C_{\ell}^{\mathrm{kSZ}g})^{2}\right]
\end{split}
\end{equation}

If we ignore the clustering terms, we recover the variance of a single measurement scaled by the number of galaxies, $\sigma^2_{(1)}/N_g$, which assumes independent measurements around each galaxy. At high number densities, the CAP filters around neighboring galaxies overlap; since the filter is compensated, the resulting correlations average out for randomly placed galaxies, but galaxy clustering leaves a net contribution, captured in the Gaussian approximation by the $C_\ell^{gg}$ term in Eq.~\eqref{eq:ksz_err_Ngal}. In data analyses, the covariance is instead estimated with bootstrap or block-bootstrap methods~\cite{cap2021, Hadzhiyska2026, Qu2026}.

\subsubsection{DM}

Error on a single CAP measurement of $\tau_{g}$ using FRB DM can be computed similarly to the error for a CAP-filtered kSZ:

\begin{equation}\label{eq:DM_err_one_gal}
    \sigma^{2}_{\mathcal{D}, (1)}(\theta_{d})=\int \frac{d\ell}{2\pi}\ell\tilde{\Psi}^{2}_{\theta_{d}}(\ell)b_{\ell}^{2}(C_{\ell}^{\mathcal{D}\mathcal{D}}+N^{\mathcal{D}})
\end{equation}

The noise in the DM field is dominated by shot noise at high $\ell$ so $C_{\ell}^{\mathcal{D}\mathcal{D}}+N^{\mathcal{D}}\approx N^{\mathcal{D}}$. Since $N^{\mathcal{D}}$ does not have an $\ell$ dependence when the beam is not included (see Eq.~\ref{eq:NDM}), we can also simplify the filter integral analytically in that case. We include the details of the analytic derivation in Appendix \ref{app:DM_deriv} and also show that we can obtain the same expression using simple error propagation. 

To compute the error on a stacked DM measurement, we again use:

\begin{equation}\label{eq:DM_err_many_gal}
\begin{split}
    \sigma^{2}_{\mathcal{D}}(\theta_{d})=\frac{1}{A_{\rm survey}}\int \frac{d\ell}{2\pi}\ell\tilde{\Psi}^{2}_{\theta_{d}}(\ell)b_{\ell}^{2}\\\times\left[(C_{\ell}^{\mathcal{D}\mathcal{D}}+N^{\mathcal{D}})(\tilde{C}_{\ell}^{gg}+\tilde{N}_{\ell}^{gg})+(\tilde{C}_{\ell}^{\mathcal{D}g})^{2}\right]
\end{split}
\end{equation}

\section{Results}
\subsection{Fourier Space}\label{sec:results_fourier}
\begin{figure*}
    \centering
    \includegraphics[width=\linewidth]{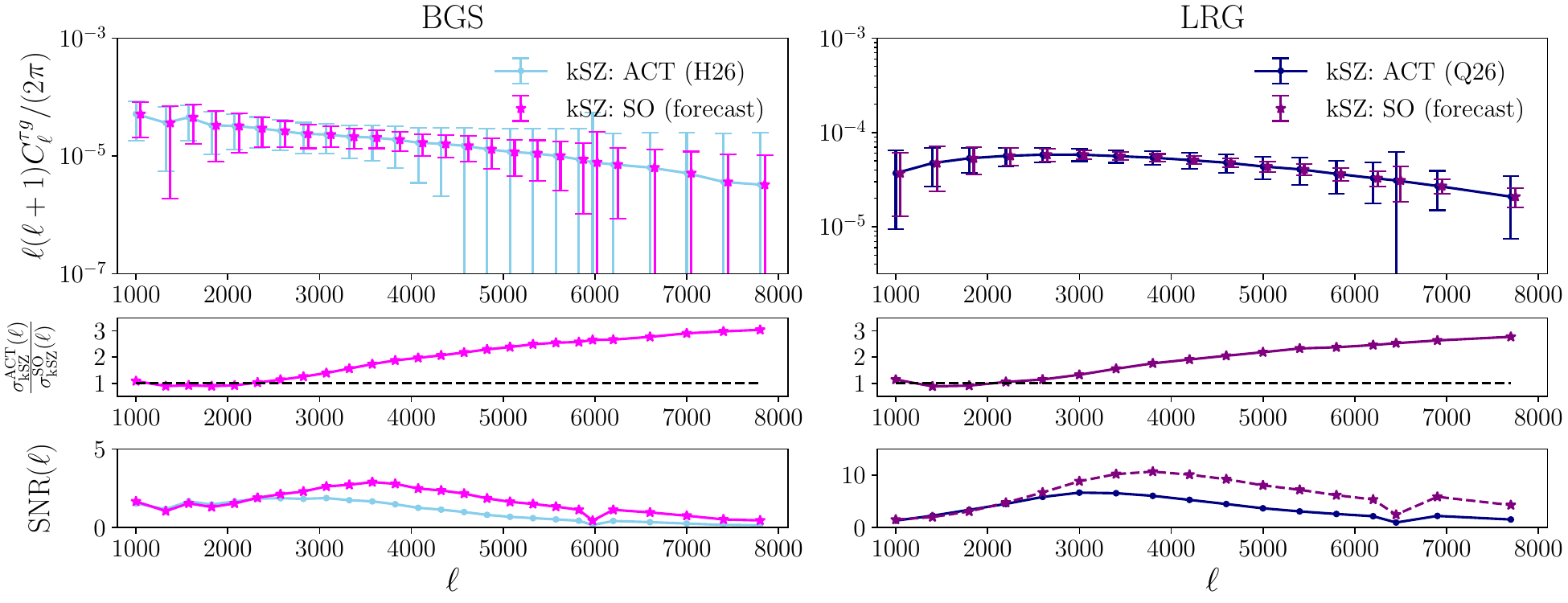}
    \caption{Comparison between SO forecasts and constraints on $C_{\ell}^{\tau g}$ in \citetalias{Hadzhiyska2026} (left) and \citetalias{Qu2026} (right) using BGS and LRGs, respectively. In the top panels, we plot the best-fit curves from the two analyses, along with the error bars, with SO forecast results offset horizontally. In the second panel, we plot the ratio between the errors. In the bottom panel, we plot per-$\ell$ bin SNR, where we use best-fit curves from the data constraints for the signal.}
    \label{fig:compare_to_ACT_Fourier}
\end{figure*}
In Fig.~\ref{fig:compare_to_ACT_Fourier} we show a comparison between the Fourier-space forecasts and the latest results obtained using the Atacama Cosmology Telescope (ACT) Data Release 6 (ACT DR6) and the spectroscopic galaxy samples from DESI Data Release 2 (DESI DR2). Left (right) columns show $C_{\ell}^{\tau g}$ constraints from \citetalias{Hadzhiyska2026} (\citetalias{Qu2026}) for BGS (LRGs) obtained using ACT x DESI compared to forecasts for SO x DESI, assuming the same galaxy samples. For the forecasts, we use SO post-component separation noise power spectra as described in Sec.~\ref{sec:signals} combined with the lensed primary CMB temperature power spectra, scaled by the cross-correlation coefficient of the velocity reconstruction, $r$. 

We plot the best-fit $C_{\ell}^{\tau g}$ for the signal and show the error bars from the data in light blue (dark blue) compared to SO forecasts in magenta (purple) for BGS (LRGs). The error bars are offset horizontally for clarity. For this comparison, we use $f_{\rm sky}=0.12$, galaxy redshift distributions from the papers, and r=0.64/r=0.65 for the BGS and LRGs, respectively, for direct comparison to \citetalias{Hadzhiyska2026} and \citetalias{Qu2026}. The total number of galaxies is N$^{\rm BGS}_{g}=2,262,860/$N$^{\rm LRG}_{g}=2,376,871$.
Since $C_{\ell}^{\tau g}$ and $C_{\ell}^{\rm kSZ kSZ}$ have minimal effects on noise, we use the same curves as outlined in Sec.~\ref{sec:theory_fourier} using a fitting function from Ref.~\cite{Battaglia2016}. The middle panel shows ratios between errors achieved with ACT and SO forecasts. In the bottom panel, we plot per-$\ell$ bin signal-to-noise ratios (SNR; SNR$(\ell)=C_{\ell}^{\tau g}(\ell)/\sigma_{\tau g}(\ell)$). 

Since noise is dominated by the primary CMB at large scales, we do not expect to see improvement from SO data there. The agreement with \citetalias{Hadzhiyska2026} is within $\sim 20\%$ at $\ell<3000$, and we see up to a factor of $\sim3$ improvement in errors between SO and ACT at high $\ell$. Similarly, the comparison with \citetalias{Qu2026} agrees to $\sim13\%$ at $\ell<3000$ and at high $\ell$, we see an improvement up to a factor of $\sim 3$. We note that even though we use the same galaxy redshift distributions as in \citetalias{Hadzhiyska2026},\citetalias{Qu2026} to predict $C_{\ell}^{gg}$ for these comparisons, small discrepancies in $C_{\ell}^{gg}$ computed using the HOD framework used in this paper can affect the differences between our forecasts and the data constraints from ACT at large scales. In practice, we are only interested in the relative comparison between kSZ and FRBs in this paper and our noise assumptions for FRBs (both DM variance and number of FRBs) are only approximate. Thus, we deem the agreement in Fig.~\ref{fig:compare_to_ACT_Fourier} as sufficient. 

\begin{figure*}
    \centering
    \includegraphics[width=\linewidth]{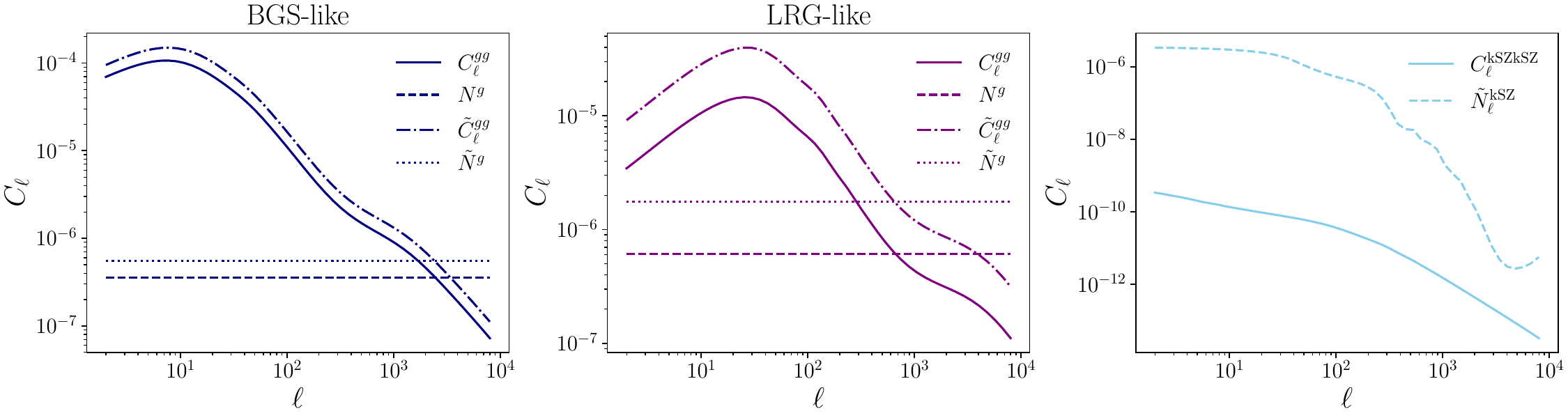}
    \caption{(1) BGS galaxy angular power spectra ($C_{\ell}^{gg}$, solid) and shot noise ($N_{\ell}^{g}$, dashed). Weighted BGS galaxy power spectra ($\tilde{C}_{\ell}^{gg}$ using weights $w(z)=1+z$, dot-dashed) and the corresponding noise ($\tilde{N}_{\ell}^{g}$, dotted) are also shown. (2) Same quantities plotted for LRGs. (3) kSZ angular power spectra ($C_{\ell}^{\rm kSZkSZ}$, solid) and noise ($\tilde{N}_{\ell}^{\rm kSZ}$) in units of $\tau$. Note that kSZ noise comprises the primary CMB and SO noise power spectra. We plot noise, which is already scaled to account for uncertainty in velocity reconstruction assuming r=0.65 (see Sec.~\ref{sec:signals} and Eq.~\ref{eq:ksz_noise}).}
    \label{fig:fourier_cls_noise}
\end{figure*}
\begin{figure*}
    \centering
    \includegraphics[width=\linewidth]{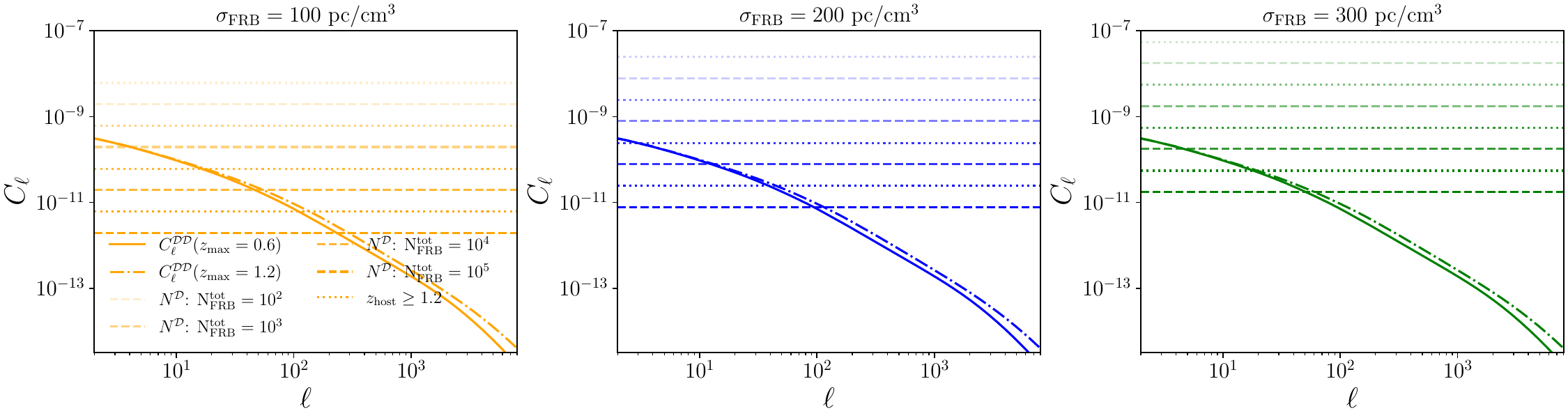}
    \caption{DM noise power spectra ($N_{\ell}^{\mathcal{D}}$) assuming different levels of uncertainty in FRB DM: $\sigma_{\rm FRB}=100/200/300$ pc/cm$^{3}$ (shown in different panels) and the total number of FRBs observed (different shades). DM angular power spectrum ($C_{\ell}^{\mathcal{D}\mathcal{D}}$) integrated to $z_{\rm max}=0.6 (z_{\rm max}=1.2)$ is plotted in solid (dot-dashed). Dashed lines correspond to noise considering the number of FRBs with $z_{\rm host}\geq0.6$ for cross-correlations with BGS, while dotted lines to using FRBs with $z_{\rm host}\geq1.2$ for cross-correlations with LRGs.}
    \label{fig:fourier_cls_DM}
\end{figure*}

In Fig.~\ref{fig:fourier_cls_noise} and Fig.~\ref{fig:fourier_cls_DM} we plot noise and signal power spectra for galaxies, kSZ, and FRBs that we use in our main forecast comparison on $C_{\ell}^{\tau g}$ constraints from kSZ and FRBs. The left and middle panels in Fig.~\ref{fig:fourier_cls_noise} show galaxy power spectra for DESI-like BGS and LRG samples, respectively. The panels show both standard galaxy angular power spectra $C_{\ell}^{gg}$ (solid) and the redshift-weighted power spectra $\tilde{C}_{\ell}^{gg}$ (dot-dashed, $w(z)=1+z$) with their corresponding shot noise. BGS-like sample has a higher number density: galaxy power spectra are signal-dominated at $\ell\lesssim2000$. On the other hand, the LRG-like sample is shot-noise dominated at $\ell\gtrsim800$. Third panel in Fig.~\ref{fig:fourier_cls_noise} shows kSZ angular power spectrum ($C_{\ell}^{\rm kSZ kSZ}$) and the kSZ noise ($\tilde{N}_{\ell}^{\rm kSZ}$). Both power spectra are shown in terms of $\tau$ and do not include the SO beam. The kSZ noise includes uncertainty in velocity reconstruction, assuming $r=0.65$ (see Sec. \ref{sec:signals}). kSZ is noise-dominated across all scales. 

Fig.~\ref{fig:fourier_cls_DM} shows DM noise ($N^{\mathcal{D}}$) vs. DM auto-power spectra ($C_{\ell}^{\mathcal{D}\mathcal{D}}$) for several noise scenarios. Different panels correspond to varying levels of uncertainty in DM: $\sigma_{\rm FRB}=100/200/300$ pc/cm$^{3}$. Varying shades of color correspond to different numbers of total observed FRBs. We see that in the most optimistic cases for DM power spectra, it is only signal-dominated at $\ell\lesssim300$. With the current number of FRBs, $O(100)$, the power spectra are noise-dominated at all scales. 

\begin{figure*}
    \centering
    \includegraphics[width=\linewidth]{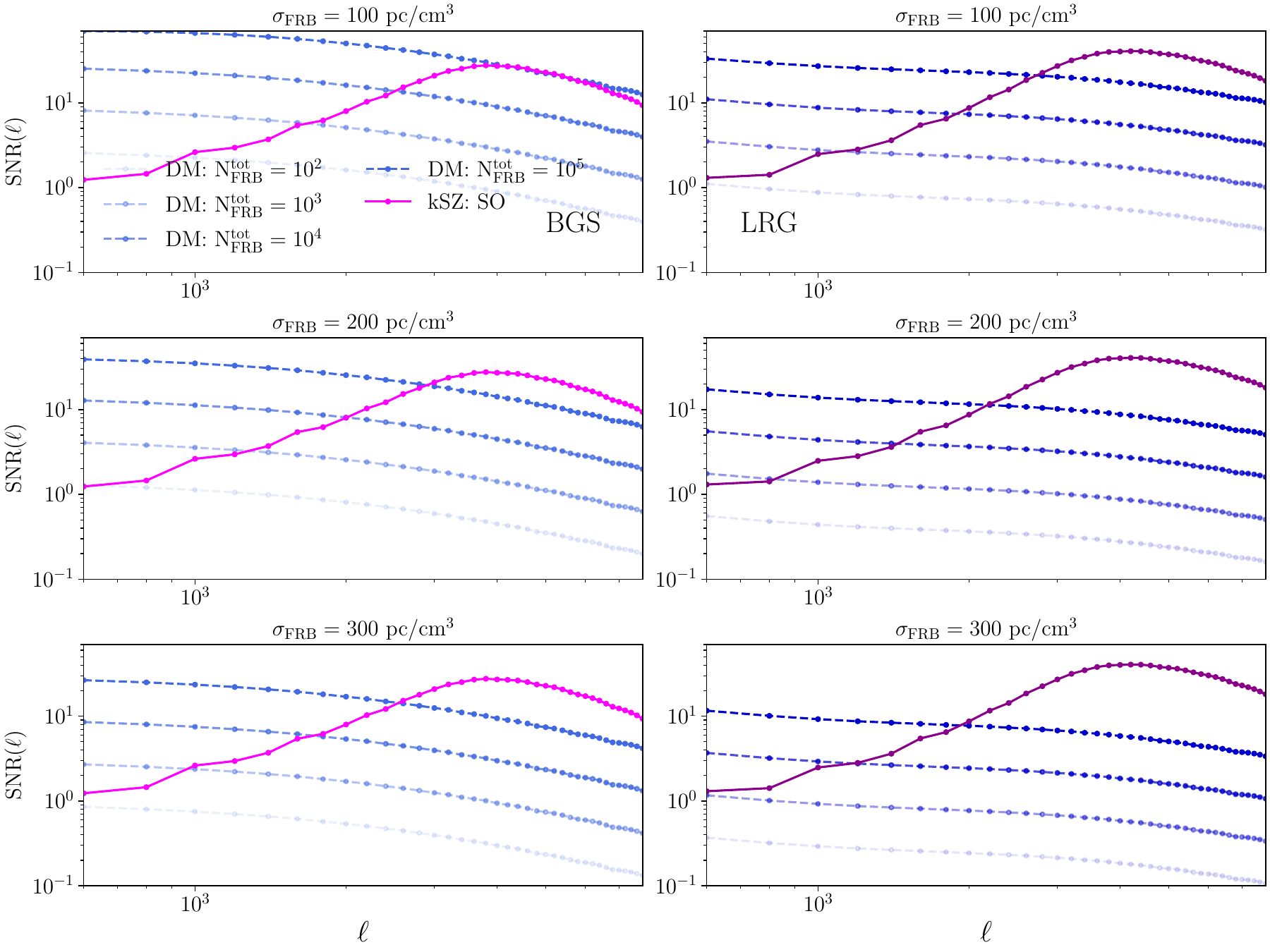}
    \caption{Comparison between per-$\ell$ bin SNR for $C_{\ell}^{\tau g}$ measurement from FRBs (light blue/dark blue dashed) and kSZ (magenta/purple solid). Columns correspond to BGS-like (left) and LRG-like (right) galaxies. Different rows show results for different levels of expected noise in FRB DM. Forecasts are shown assuming $f_{\rm sky}=0.24$ and $\Delta\ell=200$. Different shades correspond to different numbers of total FRBs. Note that for BGS and LRG forecasts, only FRBs with $z_{\rm host}\geq0.6$ and $z_{\rm host}\geq1.2$ from the N$^{\rm tot}_{\rm FRB}$ are considered, respectively.}
    \label{fig:compare_FRB_SO_Fourier}
\end{figure*}

In Fig. \ref{fig:compare_FRB_SO_Fourier}, we show our main results in Fourier space: comparison between the SNR$(\ell)$ on $C_{\ell}^{\tau g}$ per-$\ell$ bin from FRB DM and kSZ. The left (right) columns display results for BGS (LRG) samples. Different shades of the lines correspond to different numbers of total observed FRBs. For reference, DSA, which is planned to start operations in 2029, is expected to observe $\sim10^{5}$ FRBs (or $10^{4}$ per year) so N$^{\rm tot}_{\rm FRB}=10^{5}$ corresponds to the most optimistic case for the number of localized FRBs with a DSA-like survey \cite{DSA2019, DSA2026}. $10^{2}$ corresponds to the current available sample of localized FRBs, while $10^{3}-10^{4}$ corresponds to roughly the numbers we expect at the start or within the first year of DSA. Different panels show results for different values of $\sigma_{\rm FRB}$. SNR on $C_{\ell}^{\tau g}$ from kSZ is shown using solid curves. For these forecasts, we assume $f_{\rm sky}=0.24$ (based on 10,000 deg$^{2}$ overlap between DESI and SO \cite{SOnoise_enhanced}), linearly spaced multipole bins between $\ell=500-8000$ with $\Delta\ell=200$, and we include the SO beam. For self-consistency, we plot the Fourier forecasts using all the models computed in this paper since we are interested in the relative comparison between FRBs and kSZ. However, note that the SNR($\ell$) in these plots is higher than what is expected from data constraints by about a factor of $\approx2-4$ (e.g., \citetalias{Hadzhiyska2026, Qu2026}), due to the known overestimation of $C_{\ell}^{\tau g}$ using the electron prescription from Ref. \cite{Battaglia2016}. 

We see that the noise from kSZ is lower at small scales, with an exact cross-over in $\ell$ where FRB DM outperforms kSZ, dependent on FRB noise levels. With $O(100)$, which corresponds to the present-day number of localized FRBs, kSZ always gives better results, except at $\ell<1000$ in the most optimistic case for FRBs ($\sigma_{\rm FRB}=100$ pc/cm$^{3}$ and cross-correlations with BGS). For cross-correlations with LRGs, this is also mostly true for N$^{\rm tot}_{\rm FRB}=10^{3}$. With N$^{\rm tot}_{\rm FRB}=10^{4}-10^{5}$, FRBs provide tighter constraints at large scales in most cases, with up to a factor of 57(25) improvement at the largest scales when considering the most optimistic FRB noise levels for cross-correlations with BGS(LRGs) and up to a factor of 32(13) using $\sigma_{\rm FRB}=200$ pc/cm$^{3}$. Note that in real space, we only consider $\theta_{d}$ up to 10.75 arcmin for BGS and 6 arcmin for LRGs. At $\ell=1000$ ($\ell=1800$), the improvement from N$^{\rm tot}_{\rm FRB}=10^{5}$ FRBs for BGS(LRGs) cross-correlations is a factor of $\approx25(4)$ using $\sigma_{\rm FRB}=100$ pc/cm$^{3}$ and $\approx13(2)$ using  $\sigma_{\rm FRB}=200$ pc/cm$^{3}$.

Taking N$^{\rm tot}_{\rm FRB}=10^{4}$ and $\sigma_{\rm FRB}=200$ pc/cm$^{3}$ (near-future sample of FRBs and moderate noise), we see that kSZ outperforms at the highest $\ell$s by up to a factor of 5(11) for BGS(LRGs). At $\ell=1000$ FRBs perform $\approx4$ times better in BGS cross-correlations and at $\ell=1800$ kSZ gives tighter constraints by a factor of $\approx2$ in LRG cross-correlations.  

We note that excluding $C_{\ell}^{gg}$ in the Fourier-space forecasts (Eq. \ref{eq:fourier_forecast}) can lead up to a factor of $\sim2.2 (1.1)$ smaller error bars at the largest (smallest) scales from FRBs and kSZ, but has a small effect on the relative difference between the two probes. Thus, any inaccuracies in $C_{\ell}^{gg}$ are not important in these forecast comparisons. Including or excluding $C_{\ell}^{\rm kSZkSZ}$ and $C_{\ell}^{\rm \tau g}$ has a small effect even on individual forecasts, as expected (within $\sim 2\%$ impact). 

Finally, $C_{\ell}^{\mathcal{D}\mathcal{D}}$ depends on the details of the electron distribution in halos, for which we use a fitting formula from Ref.~\cite{Battaglia2016}. We check that multiplying or dividing $C_{\ell}^{\mathcal{D}\mathcal{D}}$ by a factor of 2 or 4 has a small effect on FRB DM forecasts ($\sim20\%$ difference in the most extreme case and at the largest scales), as expected since we are shot-noise dominated in most cases, as shown in Fig.~\ref{fig:fourier_cls_DM}. Thus, we have checked that any mis-modeling of the electron power spectra does not have a significant impact on the results. 


\subsection{Real space}\label{sec:results_real}
\begin{figure*}
    \centering
    \includegraphics[width=\linewidth]{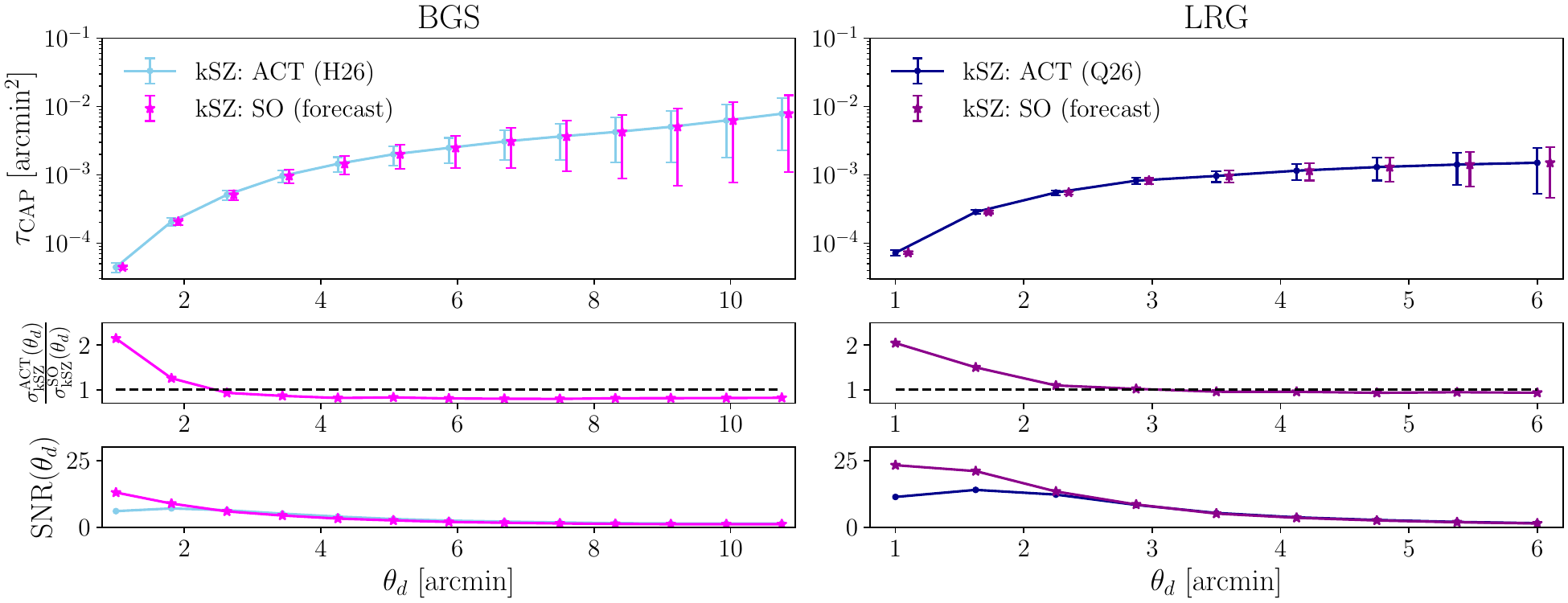}
    \caption{\textit{Left:} Comparison between the errors from ACT x DESI measurements in \citetalias{Hadzhiyska2026} using BGS (r=0.64, N$_{g}=2,262,860$) and forecasts from kSZ using SO. The middle panel shows the ratio between the two. As expected, SO gives tighter constraints at small radii. The bottom panel shows per-aperture SNR, taking the measurement from \citetalias{Hadzhiyska2026} as the signal. \textit{Right:} Same comparison as on the left but to the measurements using LRGs in \citetalias{Qu2026} (r=0.65, N$_{g}=2,376,871$).}
    \label{fig:compare_to_ACT}
\end{figure*}
\begin{figure*}
    \centering
    \includegraphics[width=0.9\linewidth]{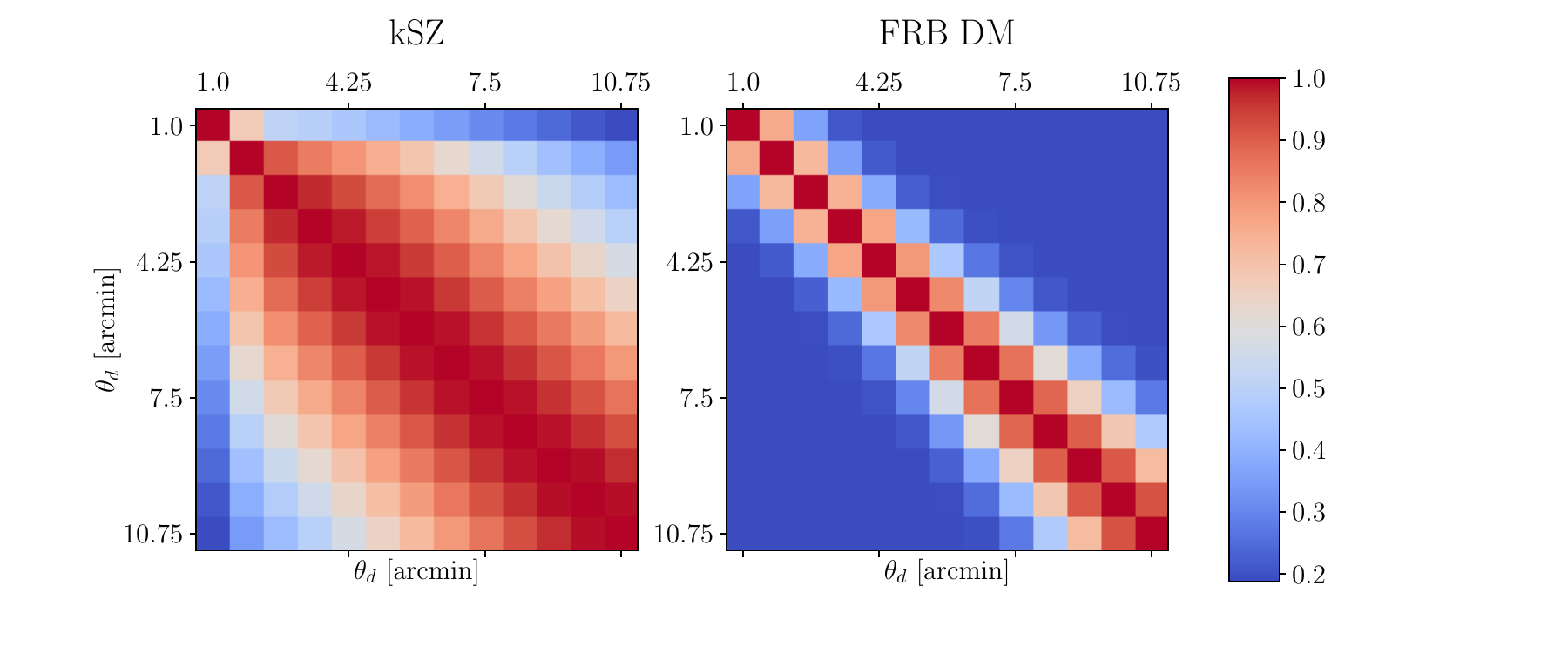}
    \caption{Correlation matrices for the CAP-filtered measurements from kSZ (left) and FRB DM (right). kSZ shows a high level of correlation at large aperture radii due to primary CMB noise, while FRB DM shows little correlation between different apertures.}
    \label{fig:corr}
\end{figure*}
As a cross-check of the real-space forecast set-up, we show a comparison between forecasts on CAP-filtered optical depth $\tau_{\rm CAP}$ from kSZ with SO and ACT x DESI analysis results in Fig.~\ref{fig:compare_to_ACT}. Similar to the Fourier-space comparison, in the top left panel, we show a comparison between SO forecasts (magenta star markers) and constraints from \citetalias{Hadzhiyska2026} (light blue circles) using the BGS galaxies. In the top right panel, we show a comparison to \citetalias{Qu2026} (dark blue circles), which uses LRGs. In the middle panels, we show the ratios between the error bars obtained from data and SO forecasts. In the bottom panels, we show per-aperture radii SNRs (SNR$(\theta_d)=\tau_{\rm CAP}(\theta_d)/\sigma_{\tau}(\theta_d)$), where we again use the signal curves from \citetalias{Hadzhiyska2026} and \citetalias{Qu2026} when computing SNRs.

Analogously to Fourier space, we expect the errors at large $\theta_{d}$ to match between SO forecasts and ACT results, given that we have used the same galaxy distributions in this comparison. In practice, we simply used signal and noise power spectra in our forecasts, while \citetalias{Hadzhiyska2026} and \citetalias{Qu2026} use block-bootstrapping to accurately estimate the covariance, accounting for any non-uniformity of noise and other observational and foreground effects \cite{cap2021}. Thus, we expect to see some differences. Our kSZ forecasts overestimate the errors by up to $\sim 7\%$ at the largest radii ($> 9$ arcmin) for BGS and by up to $\sim 23\%$ at $\sim 5-6$ arcmin for LRGs. Part of the difference again could be a slight mismatch in the exact $C_{\ell}^{gg}$ between our prediction and the measurements. At the smallest radii, we see that the constraints are expected to improve by up to a factor of $\sim 2$ using SO data compared to ACT. 

\begin{figure*}
    \centering
    \includegraphics[width=\linewidth]{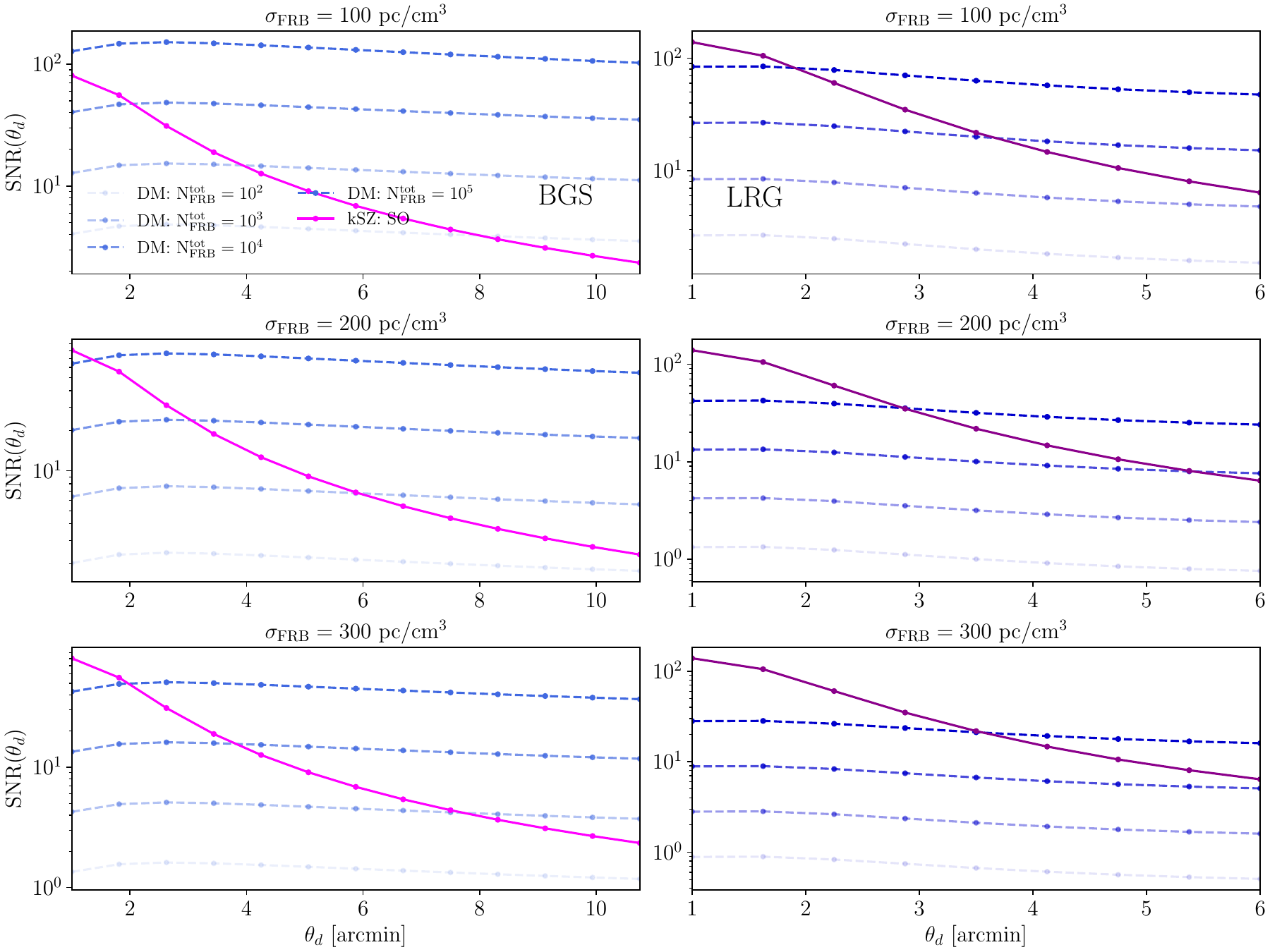}
    \caption{Comparison between $\tau_{\rm CAP}$ per-aperture SNRs using FRB DM (light blue/dark blue dashed) and kSZ (magenta/purple solid). The columns show comparisons between stacking on $\sim8.4$ million BGS (left) and $\sim4.9$ million LRGs (right), respectively. Different rows correspond to different levels of uncertainty in FRB DM ($\sigma_{\rm FRB}=100/200/300$ pc/cm$^{3}$). For stacking on BGS galaxies, we take FRBs with $z_{\rm host}>0.6$, while for LRGs we consider FRBs with $z_{\rm host}>1.2$. The results are shown for different numbers of total observed FRBs: N$^{\rm tot}_{\rm FRB}=10^{2},10^{3}, 10^{4}, 10^{5}$.}
    \label{fig:compare_FRB_SO}
\end{figure*}

In Fig.~\ref{fig:corr} we show the correlation matrices for the CAP-filtered measurements from kSZ (left) and FRB DM (right) for a single galaxy. It can be clearly seen from the kSZ correlation matrix that $\theta_{d}>2$ arcmin measurements are increasingly correlated due to the primary CMB dominating the noise power spectrum at large scales. On the other hand, the FRB DM correlation matrix shows little correlation across different apertures. 


Finally, in Fig. ~\ref{fig:compare_FRB_SO} we show a comparison between forecasts on $\tau_{\rm CAP}$ from kSZ using SO noise and those from FRB DM for different N$^{\rm tot}_{\rm FRB}$ and $\sigma_{\rm FRB}$. We plot per-aperture SNR. We show results for BGS galaxies in the left column ($\sim8.4$ million galaxies) and results for LRGs in the right column ($\sim4.9$ million galaxies). Here again, we assume $f_{\rm sky}=0.24$, $r=0.65$, and use our theoretically predicted profiles using Eq.~\ref{eq:real_profile} for self-consistency, but its absolute amplitude is biased high due to the electron prescription we use.

In the most advantageous set-up and for the most optimistic cases for FRB DM noise levels (stacking on BGS, $\sigma_{\rm FRB}=100$ pc/cm$^{3}$), we see that FRB DM outperforms kSZ across nearly all aperture radii when N$^{\rm tot}_{\rm FRB}=10^{5}$ and at $\theta_{d}\gtrsim2$ arcmin when N$^{\rm tot}_{\rm FRB}=10^{4}$. The errors from FRB DM are up to a factor of $\sim 44$ smaller at the largest radii for N$^{\rm tot}_{\rm FRB}=10^{5}$, but only up to $\sim15$ better with N$^{\rm tot}_{\rm FRB}=10^{4}$. In the case of higher noise levels $\sigma_{\rm FRB}=200/300$ pc/cm$^{3}$, FRBs still give tighter errors compared to SO with N$^{\rm tot}_{\rm FRB}=10^{5}$ at most apertures when cross-correlating with BGS galaxies. For LRGs, kSZ performs better than N$^{\rm tot}_{\rm FRB}=10^{5}$ FRBs at the smallest apertures, with up to a factor of $\sim5$ improvement, while FRBs still perform better at large scales. For $10^{2}-10^{3}$ FRBs, kSZ outperforms across all aperture radii in cross-correlation with LRGs. 

Taking N$^{\rm tot}_{\rm FRB}=10^{4}$ and $\sigma_{\rm FRB}=200$ pc/cm$^{3}$ as our fiducial set-up, we see that in BGS cross-correlations, FRBs perform better at $>3$ arcmin up to factor of 7.5, while kSZ gives tighter constraints across small apertures ($<5$ arcmin) in LRG cross-correlations with up to a factor of 10 better constraining power. 


\section{Discussion $\&$ conclusions}\label{sec:conclusion}
\begin{figure*}
    \centering
    \includegraphics[width=0.9\linewidth]{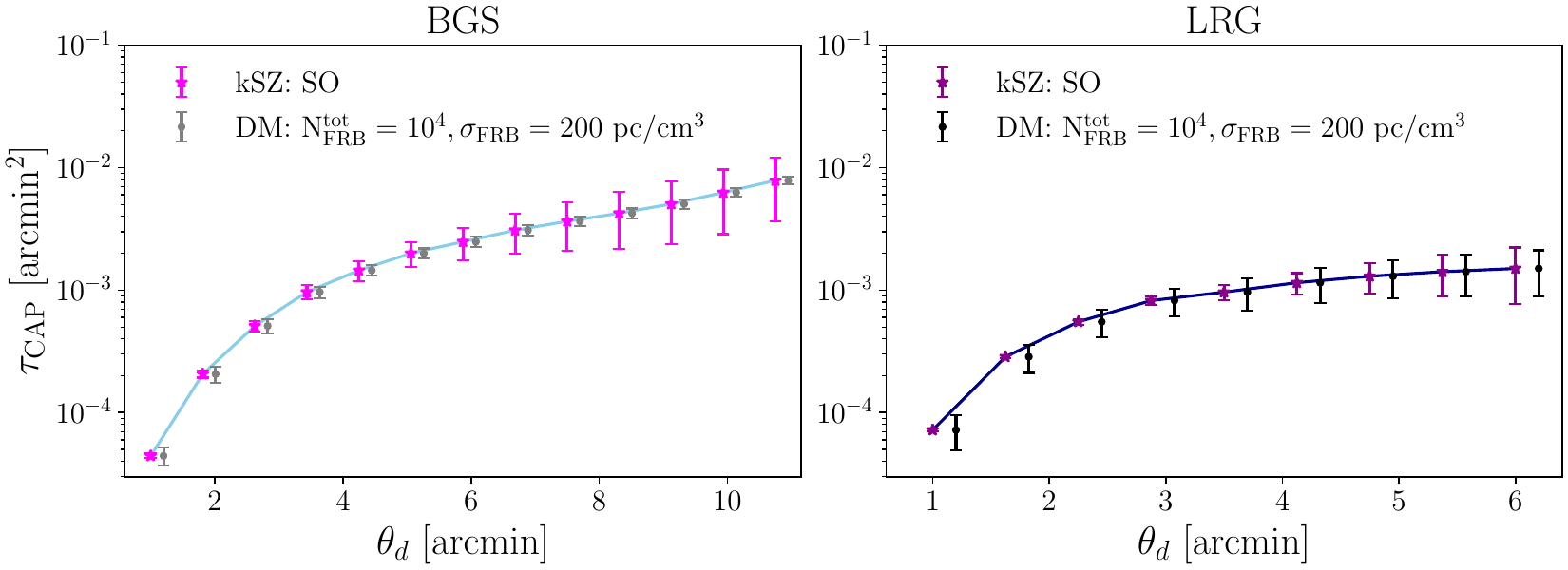}
    \caption{Expected constraints on $\tau_{\rm CAP}$ from SO kSZ measurements (magenta/purple stars) and FRBs (grey/black circles). We plot the measurements from \citetalias{Hadzhiyska2026} (\citetalias{Qu2026}) in light blue (dark blue) for reference. }
    \label{fig:real_example}
\end{figure*}
\begin{figure*}
    \centering
    \includegraphics[width=0.9\linewidth]{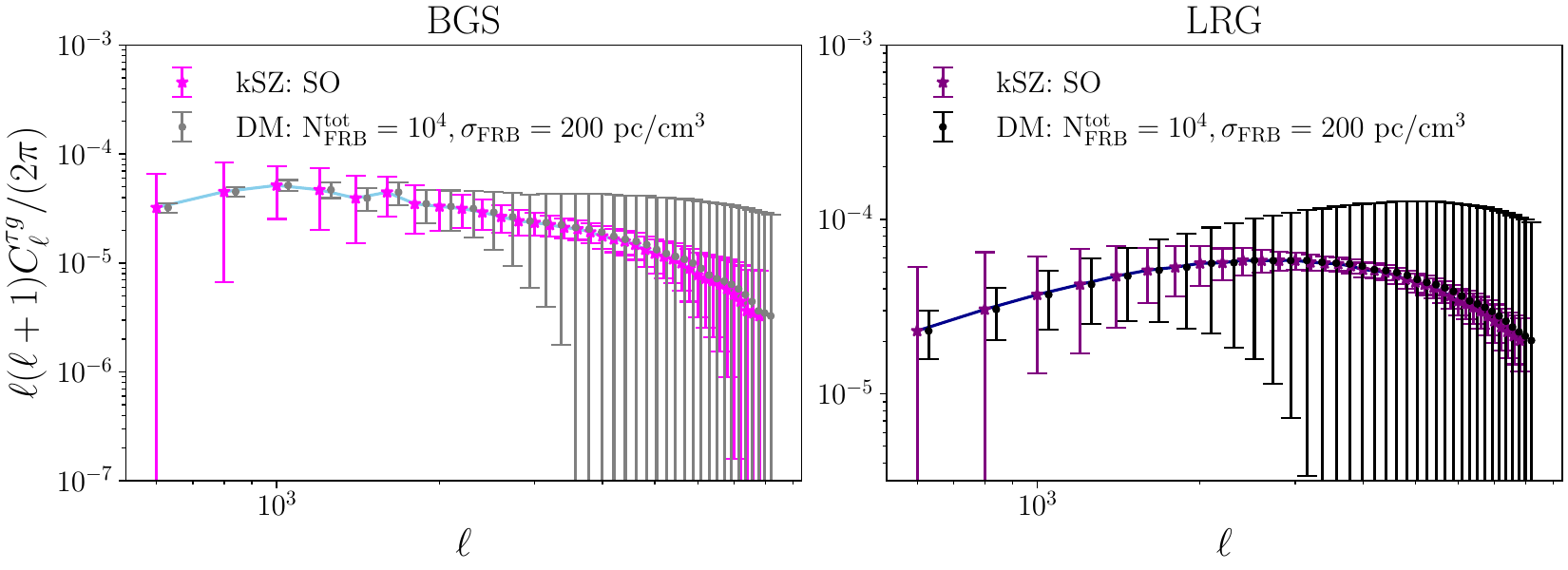}
    \caption{Same as Fig.~\ref{fig:real_example} but for Fourier forecasts on $C_{\ell}^{\tau g}$.}
    \label{fig:fourier_example}
\end{figure*}

In this work, we presented a comparison between kSZ and FRB DM cross-correlations with galaxies in Fourier and real space. The two tracers are promising probes of the ionized gas at different scales. kSZ measurements are dominated by the primary CMB noise at $\ell\lesssim3000$ -- lower-noise CMB measurements alone cannot improve the constraints from kSZ at large scales. FRBs, on the other hand, are shot-noise dominated at small scales. Together, the two probes can provide independent and complementary constraints on the distribution of electrons inside and on the outskirts of halos via cross-correlations with galaxies. This scale complementarity is consistent with previous work, which found that FRB DM--galaxy cross-correlations are sensitive to larger scales than kSZ~\cite{Madhavacheril2019, McCarty2026, Ebina2026ksz}.


We considered constraints attainable with SO and those with different numbers of localized FRBs in cross-correlation with DESI-like BGS and LRGs. In the forecasts, we included FRBs with $z_{\rm host}> 0.6(1.2)$ for BGS (LRG) cross-correlations for direct comparison of FRBs to the CMB: FRBs `backlight' the ionized gas within and around all galaxies at $z<z_{\rm host}$.

In Fourier space, we computed forecasts on angular cross-power spectra between optical depth and galaxies, $C_{\ell}^{\tau g}$. In the most optimistic scenario for FRBs ($\sigma_{\rm FRB}=100$ pc/cm$^{3}$, N$^{\rm tot}_{\rm FRB}=10^{5}$), we find a factor of $\sim25(4)$ improvement at $\ell=1000(\ell=1800)$ compared to kSZ in cross-correlation with BGS(LRGs), while kSZ always gives tighter constraints at $\ell\gtrsim 3000$ for higher $\sigma_{\rm FRB}$ with up to a factor of $\sim5$ improvement at high $\ell$ in the case of LRGs even with N$^{\rm tot}_{\rm FRB}=10^{5}$.

In real space, we computed forecasts for CAP-filtered stacked optical depth $\tau_{\rm CAP}(\theta_{d})$, finding that substantial improvement (factors of $\sim 2.5-44$) in constraints from FRB DM compared to kSZ is achievable with N$^{\rm tot}_{\rm FRB}=10^{5}$ FRBs at the largest scales for $\sigma_{\rm FRB}=100-300$ pc/cm$^{3}$. At small scales, even with N$^{\rm tot}_{\rm FRB}=10^{5}$ FRBs, kSZ can give better constraints by factors of $\sim2-5$ for $\sigma_{\rm FRB}=100-300$ pc/cm$^{3}$ in cross-correlation with LRGs.

In Fig. \ref{fig:real_example} and Fig.~\ref{fig:fourier_example}, we show the forecasts for our baseline FRB noise levels ($\sigma_{\rm FRB}=200$ pc/cm$^{3}$, N$^{\rm tot}_{\rm FRB}=10^{4}$) plotted together with the constraints from \citetalias{Hadzhiyska2026} and \citetalias{Qu2026} for reference. Given the clear complementarity of the two probes when considering the same galaxy samples, it will be interesting to perform joint constraints using kSZ and FRBs and the same galaxy tracer samples, leveraging the two signals to obtain the most precise measurements of the $\tau$ profiles. Moreover, the two probes can be used to place constraints on potential systematics affecting each measurement or on cosmological parameters. Combining kSZ and FRBs isolates the velocity factor in the kSZ signal, breaking the optical depth degeneracy~\cite{Madhavacheril2019}. Their ratio constrains the product $r\,f\sigma_8$, where $f$ is the growth rate, which can be used either to measure $f\sigma_8$, given a calibration of the velocity reconstruction, or to test the reconstruction given external $f\sigma_8$ constraints, as first attempted in Ref.~\cite{McCarty2026}. Similarly, FRBs can calibrate the kSZ velocity reconstruction bias $b_v$~\cite{Smith2018}, which arises from the mismatch between the true and assumed small-scale galaxy-electron power spectrum and is currently marginalized over in kSZ tomography constraints on primordial non-Gaussianity \cite{Munchmeyer:2018eey, Hotinli2025, McCarthy2025, Chaussidon:2026vmn}. kSZ, on the other hand, could be used to quantify the host variance uncertainty in FRB measurements. Because both probes share the same galaxies and electrons, much of the sample variance cancels in the ratio, and the complementary scale sensitivity found here means the combination is most powerful at intermediate scales where the two probes have comparable SNR.

Recent results from Ref.~\cite{McCarty2026} and the forecasts in this work highlight the current possibilities and future potential for constraining both gas physics and cosmological parameters with the two probes together. We leave a quantitative forecast to future work. 

\section{Acknowledgments}
We are grateful to Liam Connor, Colin Hill, Ralf Konietzka, Calvin Leung, Samuel McCarty, Uro\v{s} Seljak, Kritti Sharma, Kendrick Smith, and Rongpu Zhou for useful discussions. We also thank Noah Sailer and Frank Qu for discussions regarding the results in their papers. S.F. is supported by Lawrence Berkeley National Laboratory and the Director, Office of Science, Office of High Energy Physics of the U.S. Department of Energy under Contract No.\ DE-AC02-05CH11231. This research used resources of the National Energy Research Scientific Computing Center (NERSC), a Department of Energy User Facility. The authors acknowledge the Texas Advanced Computing Center (TACC) at The University of Texas at Austin for providing computational resources that have contributed to the research results reported within this paper. We acknowledge the use of numpy \cite{numpy}, scipy \cite{scipy}, and matplotlib \cite{matplotlib} in this work. We also acknowledge the use of Anthropic’s Claude (Sonnet and Opus) to check our work. This research used the CBorg AI platform and resources provided by the IT Division at the Lawrence Berkeley National Laboratory (Supported by the Director, Office of Science, Office of Basic Energy Sciences, of the U.S. Department of Energy under Contract No. DE-AC02-05CH11231). This is not an official Simons Observatory Collaboration paper. 

\newpage
\appendix
\section{Filter integral}\label{app:DM_deriv}
As a cross-check of our noise computation for FRBs, we consider the case where we do not convolve FRB DM with a beam and neglect clustering in computing the variance. In such a scenario, the noise is a flat power spectrum with no $\ell$ dependence. Thus, we can analytically solve the integral in Eq.~\ref{eq:cap_err} as follows:
\begin{widetext}
\begin{equation}\label{eq:int_filter}
\begin{split}
    \sigma_{\mathcal{D},(1)}^{2}=N^{\mathcal{D}}\int_{0}^{\infty}\frac{d\ell}{2\pi}\ell\Psi^{2}_{\theta_{d}}(\ell)\\
    =\frac{N^{\mathcal{D}}}{2\pi}\left[\int_{0}^{\infty}d\ell\left(\frac{4\pi}{\ell}\theta_{d}J_{1}(\theta_{d}\ell)\right)^{2}\ell-\int_{0}^{\infty}d\ell\frac{16\pi^{2}\theta_{d}^{2}\sqrt{2}J_{1}(\theta_{d}\ell)J_{1}(\sqrt{2}\theta_{d}\ell)}{\ell}+\int_{0}^{\infty}d\ell\left(\frac{2\pi\theta_{d}\sqrt{2}}{\ell}J_{1}(\sqrt{2}\theta_{d}\ell)\right)^{2}\ell\right]\\
    = \frac{N^{\mathcal{D}}}{2\pi}\left[16\pi^{2}\theta_{d}^{2}\frac{1}{2}-16\pi^{2}\theta_{d}^{2}\sqrt{2}\frac{1}{2\sqrt{2}}+8\pi^{2}\theta_{d}^{2}\frac{1}{2}\right] = N^{\mathcal{D}}2\pi\theta_{d}^{2}
\end{split}
\end{equation}
\end{widetext}

\noindent We are able to solve the integrals using the solutions to Weber–Schafheitlin Discontinuous Integrals \footnote{\url{https://dlmf.nist.gov/10.22}} \cite{NIST:DLMF} (see Eqs. 10.22.57 and 10.22.56, respectively). Next, we can show that we can obtain the same result for a CAP filter error using direct error propagation. First, we can write explicitly a DM CAP filter measurement at some $\theta_{d}$ for a single galaxy, $\mathcal{DM}_{(1)}(\theta_{d})$, using Eq.~\ref{eq:cap_def} and Eq.~\ref{eq:cap_filter}:

\begin{equation}\label{eq:err_prop_1}
\begin{split}
    \mathcal{DM}(\theta_{d})=\int_{0}^{\theta_{d}}\mathrm{DM}(\theta)d^{2}\theta-\int_{\theta_{d}}^{\sqrt{2}\theta_{d}}\mathrm{DM}(\theta)d^{2}\theta\\=\left[D(\theta_{d})-R(\theta_{d})\right]\pi\theta_{d}^{2}
\end{split}
\end{equation}

\noindent Here, $D (R)$ denote the mean DM in a disk (ring) and we have simply substituted for the filter expression to obtain this expression. Now, the error in $\mathcal{DM}(\theta_{d})$ is 

\begin{equation}\label{eq:error_prop}
\begin{split}
\sigma_{\mathcal{D}(1)}^{2}(\theta_{d})\\=\left(\frac{\partial \mathcal{DM}(\theta_{d})}{\partial D}\sigma_{D}\right)^{2}+\left(\frac{\partial \mathcal{DM}(\theta_{d})}{\partial R}\sigma_{R}\right)^{2}
\end{split}
\end{equation}

\noindent where $\sigma_{D}(\sigma_{R})$ depend on the number of FRBs in the disk (ring), $\mathrm{N}_{\rm FRB}^{D} (\mathrm{N}_{\rm FRB}^{R})$. Since the CAP filter assumes the same area for the disk and ring, $\sigma_{D}\equiv\sigma_{R}$, we can explicitly write the error as:

\begin{equation}
    \begin{split}
        \sigma^{2}_{D(1)}=\frac{\sigma_{\rm FRB}^{2}}{\mathrm{N}^{D}_{\rm FRB}}=\frac{\sigma_{\rm FRB}^{2}}{n^{\rm 2D}_{\rm FRB}\pi\theta_{d}^{2}}
    \end{split}
\end{equation}

\noindent Substituting into Eq. ~\ref{eq:error_prop}, we obtain
\begin{equation}
    \sigma_{\mathcal{D}(1)}^{2}(\theta_{d})=2\frac{\sigma_{\rm FRB}^{2}}{n^{\rm 2D}_{\rm FRB}}\pi\theta_{d}^{2}= N^{\mathcal{D}} 2\pi\theta_{d}^{2}
\end{equation}
which is equivalent to the result in Eq. ~\ref{eq:int_filter}.

\section{Halo model 3-D power spectra}\label{app:Pij}
For completeness, we summarize the 3-D halo model power spectra implementations in \verb|HMVEC| in this appendix. Within the HOD framework, each halo contains either 1 or 0 `central' galaxies, which are located at the center. The number of `satellite' galaxies is given by some model, and they are distributed in each halo according to an NFW profile \cite{NFW}.  \verb|HMVEC| utilizes the HOD model from Refs. \cite{Leauthaud2011, Leauthaud2012}, which gives the following mean central, $\bar{N}_{c}(M)$, and satellite galaxy numbers, $\bar{N}_{s}(M)$, as a function of halo mass:

\begin{equation}
\begin{split}
    \bar{N}_{c}(M)=\frac{1}{2}-\frac{1}{2}\mathrm{erf}\left(\frac{\log_{10}(M_{*}^{\rm thresh})-\log_{10}(M_{*}(M))}{\sqrt{2}\sigma_{\ln M_{*}}}\right)\\
    \bar{N}_{s}(M)=\bar{N}_{c}(M)\left(\frac{M}{M_{\rm sat}}\right)^{\alpha_{\rm sat}}e^{-M_{\rm cut}/M}
\end{split}
\end{equation}

\noindent The total mean comoving number of galaxies can be computed by summing the centrals and satellites:

\begin{equation}
    n_{g,c}^{\rm 3D}(z)=\int dM n(M,z)(\bar{N}_{c}(M)+\bar{N}_{s}(M))
\end{equation}

\noindent Here, $M_{*}(M)$ is the stellar mass (computed using the model from Ref.~\cite{stellarmass}), $\sigma_{\ln M_{*}}=0.2$, and $\alpha_{\rm sat}=1$. $M_{\rm sat}$ and $M_{\rm cut}$ are both computed according to the `SIG$\_$MOD1' model in Ref.~\cite{Leauthaud2012} and are functions of $M_{*}^{\rm thresh}$. To compute LRG- and BGS-like galaxy power spectra, we use their comoving number densities to determine the corresponding $M_{*}^{\rm thresh}$, which then allows us to fully specify the HOD. Assuming central and satellite galaxies are maximally correlated, the 3-D galaxy power spectra can be written as:
\begin{widetext}
\begin{equation}
\begin{split}
    P_{gg}^{1h}(k,z)=\int dM \frac{n(M,z)}{(n^{\rm 3D}_{g,c}(z))^{2}}\biggl(2\bar{N}_{s}(M)u_{c}(k)u_{s}(k|M,z)
    +\frac{\bar{N}_{s}^{2}(M)}{\bar{N}_{c}(M)}u_{s}^{2}(k|M,z)\biggr)\\
    P_{gg}^{2h}(k,z)=\left[\int dMn(M,z)b(M,z)\frac{\bar{N}_{c}(M)u_{c}(k)+\bar{N}_s(M)u_{s}(k|M,z)}{n^{3D}_{g,c}(z)}\right]^{2}P_{\rm lin}(k,z)
\end{split}
\end{equation}
\end{widetext}

\noindent where $u_{s}(k|M,z)$ is the analytic mass-normalized Fourier transform of an NFW profile \cite{NFW_analytic} and $u_{c}(k)=1$. The normalization with respect to enclosed mass ensures that $u_{i/j}(k|M,z)\rightarrow1$ as $k\rightarrow0$ and, thus, the expected behavior of the power spectra at large scales. Similarly to galaxies, $P_{ee}$ is given by:

\begin{equation}
    \begin{split}
        P_{ee}^{1h}(k,z)=\int dM n(M,z)\left(\frac{M}{\rho_{m,0}}\right)^{2}u_{e}^{2}(k|M,z)\\
        P_{ee}^{2h}(k,z)=\left[\int dM n(M,z)b(M,z)\frac{M}{\rho_{m,0}}u_{e}(k|M,z)\right]^{2}\\
        \times P_{\rm lin}(k,z)\\
    \end{split}
\end{equation}
\noindent where $\rho_{m,0}$ is the matter density today, $u_{e}(k|M,z)$ is the normalized Fourier transform of the electron profile, which for a spherically symmetric profile can be computed as:

\begin{equation}
    u_{e}(k|M,z)=\frac{\int_{0}^{r_{\rm max}}dr4\pi r^{2}\frac{sin(kr)}{kr}\rho_{e}(r|M,z)}{\int_{0}^{r_{\rm max}}dr4\pi r^{2}\rho_{e}(r|M,z)}
\end{equation}

\noindent and $\rho_{e}(r|M,z)=\Omega_{b}/\Omega_{m}\rho_{\rm crit}(z)\rho_{\rm fit}(r|M,z)$. $\rho_{\rm crit}$ is the critical density and $\rho_{\rm fit}$ is the fitting function from Battaglia et al. 2016 \cite{Battaglia2016}:
\begin{equation}
\begin{split}
    \rho_{\rm fit}(x|M,z)=\rho_{0}(x/x_{c})^\gamma(1+(x/x_{c})^{\alpha})^{-(\beta+\gamma)/\alpha}\\
    \rho_{0}(M,z)=4\times10^{3}(M_{200c}/10^{14}M_{\odot})^{0.29}(1+z)^{-0.66}\\
     \alpha(M,z)=0.88(M_{200c}/10^{14}M_{\odot})^{-0.03}(1+z)^{0.19}\\ \beta(M,z)=3.83(M_{200c}/10^{14}M_{\odot})^{0.04}(1+z)^{-0.025}
\end{split}
\end{equation}
\noindent with $x_{c}=0.5$, and $\gamma=-0.2$ fixed across $M$ and $z$. $x\equiv r/R_{200c}$ and $M_{200c}$ is the mass enclosed within a sphere with $R_{200c}$, where density is 200 times $\rho_{\rm crit}(z)$. Finally, the 3-D cross power spectra are given by:
\begin{widetext}
\begin{equation}
\begin{split}
    P_{eg}^{1h}(k,z)=\int dM n(M,z)\frac{M}{\rho_{m,0}}u_{e}(k|M,z)\frac{\bar{N}_{c}(M)u_{c}(k)+\bar{N}_{s}(M)u_{s}(k|M,z)}{n^{\rm 3D}_{g,c}(z)}\\
    P_{eg}^{2h}(k,z)=\left[\int dM n(M,z)b(M,z)\frac{M}{\rho_{m,0}}u_{e}(k|M,z)\right]\left[\int dMn(M,z)b(M,z)\frac{\bar{N_{c}}(M)u_{c}(k)+\bar{N}_s(M)u_{s}(k|M,z)}{n^{\rm 3D}_{g,c}(z)}\right]P_{\rm lin}(k,z)\\
\end{split}    
\end{equation}  
\end{widetext}

\bibliography{main}
\end{document}